\DocumentMetadata{lang=en}
\documentclass{article} %

\AtBeginDocument{%
  }
\usepackage[T1]{fontenc}
\usepackage{hyperref}
\usepackage{url}
\usepackage{geometry}
\usepackage{graphicx}
\usepackage{pgffor}
\usepackage{placeins}
\usepackage{wrapfig}
\usepackage{threeparttable}
\usepackage{amsmath}
\usepackage{amsthm}
\usepackage{amsxtra}
\usepackage{pdfpages}
\usepackage{amsfonts}
\usepackage{mathtools}
\usepackage{bbm}
\usepackage{microtype}
\usepackage{booktabs}
\usepackage{xspace}
\usepackage{enumitem}
\usepackage{tabularx}
\usepackage{algorithm}
\usepackage[noend]{algpseudocode}
\usepackage{subcaption}
\usepackage{cleveref}

\usepackage{natbib}
\usepackage{authblk}

\DeclareMathOperator*{\argmin}{argmin}
\DeclareMathOperator*{\argmax}{argmax}

\newtheorem{lemma}{Lemma}
\newtheorem{theorem}{Theorem}
\newtheorem{definition}{Definition}
\newtheorem{corollary}{Corollary}
\newtheorem{claim}[lemma]{Claim}
\newtheorem{proposition}{Proposition}

\newcommand{\spara}[1]{\smallskip\noindent{\textbf{#1}}\xspace}

\newcommand{\para}[1]{\noindent{\textbf{#1}}\xspace}

\newcommand{\NP}{\ensuremath{\mathbf{NP}}\xspace}
\newcommand{\Poly}{\ensuremath{\mathbf{P}}\xspace}
\newcommand{\reals}{\ensuremath{\mathbb{R}}\xspace}

\newcommand{\CX}{\ensuremath{\mathcal{X}}\xspace}

\newcommand{\CI}{\ensuremath{\mathcal{I}}\xspace}
\newcommand{\distance}{\ensuremath{d}\xspace}
\newcommand{\consinst}{\ensuremath{((\CX,\distance), {\allowbreak}k,{\allowbreak}b,\lh)}}

\newcommand{\labcons}{\textsc{Label-Con\-sis\-tent\,$(k,z)$-Clus\-ter\-ing}\xspace}

\DeclareMathOperator{\poly}{poly}

\newcommand{\bigO}{\ensuremath{\mathcal{O}}\xspace}
\newcommand{\FPT}{\ensuremath{\mathsf{FPT}}\xspace}

\newcommand{\cost}{\ensuremath{\mathrm{cost}}\xspace}

\newcommand{\HIST}{\ensuremath{\mathrm{HIST}}\xspace}

\newcommand{\core}{{\ensuremath{\mathrm{core}}}\xspace}
\newcommand{\ecore}{{\ensuremath{\varepsilon\text{-}\mathrm{core}}}\xspace}
\newcommand{\far}{{\ensuremath{\mathsf{Far}}}\xspace}

\newcommand{\im}{\operatorname{Im}\xspace}
\newcommand{\clusterDist}{\ensuremath{\Delta}\xspace}

\newcommand{\map}{\ensuremath{f}\xspace}
\newcommand{\mapopt}{\ensuremath{\map^*}\xspace}
\newcommand{\nearestmap}{\ensuremath{\map^*_\pi}\xspace}

\newcommand{\regret}{\ensuremath{\delta}}
\newcommand{\closestx}{\ensuremath{\hat{x}}}

\newcommand{\histC}{\ensuremath{C_\lh}\xspace}
\newcommand{\lh}{\ensuremath{\psi}\xspace}

\newcommand{\algC}{\ensuremath{C_\lc}\xspace}
\newcommand{\lc}{\ensuremath{\phi}\xspace}

\newcommand{\optC}{\ensuremath{C_{\lopt}\xspace}}
\newcommand{\lopt}{\ensuremath{\phi^*}\xspace}

\newcommand{\betaC}{\ensuremath{C_{\lbeta}\xspace}}
\newcommand{\lbeta}{\ensuremath{\sigma}\xspace}

\newcommand{\bestcost}{\text{bestCost}}
\newcommand{\bestcenter}{\text{bestCenter}}

\newcommand{\LCC}{\textsc{Label-Con\-sis\-tent\,$k$-Center}\xspace}
\newcommand{\LCD}{\textsc{Label-Con\-sis\-tent\,$k$-Median}\xspace}

\newcommand{\generalproblem}{\textsc{Map-Con\-sis\-tent\,\-$(k,z)$-Clus\-ter\-ing}\xspace}
\newcommand{\ourproblem}{\textsc{Map-Con\-sis\-tent\,$k$-Median}\xspace}
\newcommand{\ourproblemmeans}{\textsc{Map-Con\-sis\-tent\,$k$-Means}\xspace}

\newcommand{\LCCMMed}{\textsc{MC\,$k$-Median}\xspace}
\newcommand{\LCCMMeans}{\textsc{MC\,$k$-Means}\xspace}
\newcommand{\LCCMCenter}{\textsc{MC\,$k$-Center}\xspace}
\newcommand{\LCCMClust}{\textsc{MC\,$(k,z)$\--Clus\-ter\-ing}\xspace}

\newcommand{\restatemarker}{\textup{[$\spadesuit$]} \ignorespaces}
\AddToHook{cmd/appendix/after}{\renewcommand{\restatemarker}{}}

\newcommand{\kmedianpp}{\textsc{$k$-median++}\xspace}
\newcommand{\fid}{\textsc{FID}\xspace}

\newcommand{\fptalgname}{\textsc{GMR}\xspace}
\newcommand{\fptalgnameslong}{\textsc{Guess}\-\textsc{Minimize}\-\textsc{Regret}\xspace}

\newcommand{\polyalgname}{\textsc{FORM}\xspace}
\newcommand{\polyalgnameslong}{\textsc{Find}\-\textsc{Optimal}\-\textsc{Regret}\-\textsc{Mapping}\xspace}

\newcommand{\OPTFID}{\textsc{OPT FID}\xspace}
\newcommand{\OPTMC}{\textsc{OPT MC}\xspace}

\newcommand{\mckp}{\textsc{MCKP}\xspace}
\newcommand{\mckplong}{\textsc{Multiple-Choice Knapsack}\xspace}

\newcommand{\opt}{{\rm OPT}}

\newcommand{\twitter}{\textit{Twitter}\xspace}
\newcommand{\onlineretail}{\textit{OnlineRetail}\xspace}
\newcommand{\power}{\textit{PowerConsumption}\xspace}
\newcommand{\uber}{\textit{Uber}\xspace}
\newcommand{\wildfire}{\textit{Wildfire}\xspace}
\newcommand{\baseline}{\textsc{Baseline}\xspace}

\begin{document}

\author[1]{Ameet Gadekar%
\thanks{Part of this work was done while the author was at CISPA Helmholtz Center for Information Security, Germany.}%
}
\author[2,3]{Aristides Gionis%
}
\author[2,3]{Thibault Marette%
}
\author[2,3]{Fabien Nie\ss en%
}

\affil[1]{Indian Institute of Technology, Dharwad, India}
\affil[2]{KTH Royal Institute of Technology, Stockholm, Sweden}
\affil[3]{Digital Futures, Stockholm, Sweden}
\affil[ ]{\texttt{ameet.gadekar@iitdh.ac.in},  \texttt{argioni@kth.se},~\texttt{marette@kth.se},~\texttt{fniessen@kth.se}}
\date{}

\title{Map-Consistent \texorpdfstring{$k$}{}-Clustering}

\maketitle

\begin{abstract}

In modern data science, clustering is often used in an iterative setting, where data evolves over time. To maintain cluster continuity across different iterations, recent work has introduced label-consistent clustering, which seeks to cluster new data while limiting changes to previous data labels (i.e., the point-to-center assignment). While this definition tracks changes point-wise, moving a center is heavily penalized by the consistency constraint, which prevents capturing natural cluster shift or merging.

To address this limitation, we introduce \generalproblem, a flexible variant where centers
are allowed to move using a mapping function, without incurring an unfair consistency penalty.
Our main result is to show that, given a $\beta$-approximation for unconstrained $k$-median, we can compute a $(\beta+2)$-approximation for \ourproblem in polynomial time. Using a randomized $(2+\varepsilon)$-approximation for $k$-median, this yields a $(4+\varepsilon)$-approximation.
We provide additional novel theoretical results,
such as constant-factor approximation for \ourproblemmeans, and a constant-factor approximation algorithm for the original \LCD (where the mapping is constrained to be the identity function) in $\FPT$ time.
Finally, we complement our theoretical results with real-world experiments, and highlight the benefits of our flexible consistency~model.
\end{abstract}

\allowdisplaybreaks

\section{Introduction}

\begin{figure}[t]
    \centering
    \includegraphics[width=0.8\linewidth]{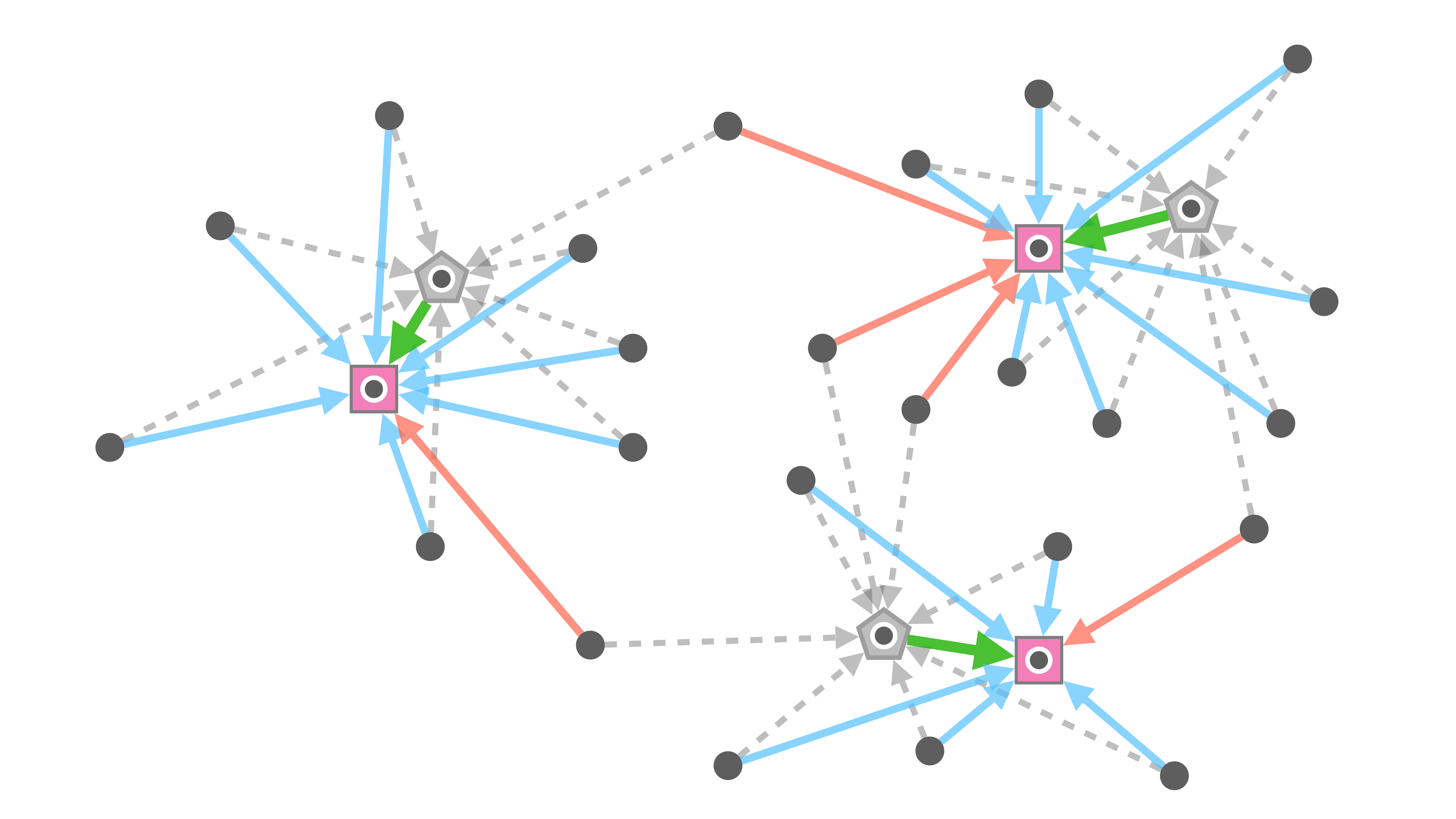}
    \caption{\label{fig:labconscost}An illustration of the main concepts of map-consistent clustering. Here we aim to cluster a dataset (black circular points) in $k=3$ clusters.
    The points marked with gray pentagons represent the historical (outdated) cluster centers, and the gray dashed arrows show the assignment of points to historical centers.
    The points marked with violet squares represent a newly opened set of cluster centers, and blue and red solid arrows illustrate the assignment of points to these new centers.
    Green arrows show the \emph{mapping} from the historical centers to the new centers.
    Finally, the red arrows show the data points that switch cluster, and count as map-consistency violations, i.e., there are 5 map-consistency violations in this example.}
     \vspace{-15pt}
\end{figure}

Modern data analysis settings are inherently dynamic, as datasets are maintained in an iterative fashion. Data points are usually added, removed and changed continuously. For example, to monitor wildfires, a human operator might have access to satellite data yielding information (e.g., heat anomalies, smoke density, moisture loss, etc.), changing over time. Clustering a snapshot of this data would reveal critical zones that need monitoring or intervention, as well as safe areas, with each cluster center roughly marking the center of a zone. Crucially, using a classical clustering algorithm on two consecutive snapshots is not guaranteed to yield similar clusters, making it difficult for a human observer to monitor the evolution of a wildfire.

Therefore, instead of recomputing a clustering from scratch, recent clustering methods focus on \emph{consistency} between two cluster outputs. Given a possibly-outdated original clustering of the data (we will refer to it as \emph{historical} clustering), the problem becomes to find a new clustering solution fitting the updated data better than the historical clustering, while not inducing too many changes to the historical clustering. Traditionally, \emph{consistent clustering} restricts the number of swapped cluster centers \citep{lattanzi2017consistent,fichtenberger2021consistent, DBLP:conf/approx/MoseleyNP24,forster2025dynamic}.

More recently, \emph{label-consistent clustering} \citep{gadekar2025label,chakraborty2025clustering} has shifted focus toward preserving individual point labels, ensuring that some structure of the clustering is preserved. However, the consistency constraint proposed in label-consistent clustering formulation effectively forces the centers to stay in place. This is a strong constraint when considering an evolving setting, as it prevents capturing natural cluster shift, or merging. Returning to the wildfire example, the proposed formulations of label-consistent clustering \citep{gadekar2025label,chakraborty2025clustering} may yield good solutions if the cluster centers are static, but are prone to fail in the presence of sustained data evolution, for example where the center of the critical zones moves.

In this paper, we introduce \generalproblem (or \LCCMClust, for short), where we relax the consistency constraint by allowing each historical center $h$ to be mapped to a newly opened center, by defining a mapping $f$. Consequently, any data point originally assigned to the historical center $h$ can be reassigned to $f(h)$ without incurring a consistency cost.
A simple example illustrating how our label-consistency constraint builds on the center mapping~$f$ is shown in Figure \ref{fig:labconscost}.

The variant we introduce has more lenient consistency constraints and allows shifting the cluster centers, in order to adapt to evolving data, while preserving consistent clustering structure.
Note that, since $f$ is not necessarily a bijection, this variant handles historical cluster merging, as two historical centers could be mapped to the same new center.

Our contributions are as follows.

\begin{itemize}
    \item We introduce the \generalproblem problem, which aims to optimize the clustering cost while ensuring a consistency constraint on the clustering structure.
    \item As our main contribution, we design a $(\beta+2)$-approximation algorithm (\Cref{thm:betaplustwopolytime}) for \LCCMMed, given a $\beta$-approx\-i\-mate solution for unconstrained $k$-median. Using the $(2+\varepsilon)$- and $(3+\varepsilon)$-approximation algorithms for $k$-median of \citet{cohen20252+} and \citet{DBLP:journals/siamcomp/AryaGKMMP04}, our algorithm yields a randomized $(4+\varepsilon)$-approximation (\Cref{cor:4epsapprox}), or a deterministic $(5+\varepsilon)$-approximation (\Cref{cor:5epsapprox}) for \LCCMMed.
    \item
    We conduct a thorough experimental evaluation on real-world datasets to demonstrate the practical efficiency of our approach.%
    \item
    Beyond our main contribution, we present the following new theoretical results: %
    ($i$)  an extension of our results to general clustering formulation, yielding a $(1.95\,\beta + 8.24)$-approximation for \LCCMMeans (\Cref{sec:kmeans});
    ($ii$) a randomized $\FPT(k,\varepsilon)$ $(2+\varepsilon)$-approximation algorithm\footnote{$\FPT(\kappa)$, for parameters $\kappa$, denotes fixed-parameter tractable in $\kappa$, i.e., running time $h(\kappa)\cdot n^{\bigO(1)}$ for some function $h$, where $n$ is the size of the instance.} for \LCCMMed
    (\Cref{sec:2epsinFPT});
    ($iii$) a randomized $(2+\varepsilon)$-approximation in $\FPT(k,\varepsilon)$ time for \LCCMMed under identity mapping ($f = \text{id}$), which yields new results for the prior formulation \citep{gadekar2025label,chakraborty2025clustering} (\Cref{sec:fptForfid}); and ($iv$) a $3$-approximation for \LCCMCenter (Appendix~\ref{sec:kcenter}).

\end{itemize}

\spara{Comparison with existing work.}
We introduce \generalproblem as a generalization of label-consistent clustering
\citep{chakraborty2025clustering,gadekar2025label},
which incorporates a consistency constraint ensuring that not too many changes on the point assignment occur.
The two papers introducing label-consistent clustering use slightly different definitions.
\citet{gadekar2025label} require all points to be assigned to the historical centers, whereas \citet{chakraborty2025clustering} allow the new points to be unassigned to the historical centers, meaning they can be assigned freely without incurring a consistency cost. These two definitions can easily be unified by introducing a weight on every point to quantify how much the point participates in the consistency cost. In this work, we focus on the unweighted case. The generalization of our results to binary weights, which covers both definitions, will be presented in future work.

The best-known guarantees for label-consistent clustering problems are a $3$-approximation for label-consistent \emph{$k$-center} \citep{gadekar2025label} and, for label-consistent \emph{$k$-median}, an algorithm whose cost is at most $\bigO(\log k)\,(\opt + \HIST)$, where $\HIST$ is the cost of the historical assignment \citep{chakraborty2025clustering}. Currently no algorithm is known for label-consistent \emph{$k$-means}. In this work, our main contribution is for the \emph{$k$-median} objective, but we also obtain results for \emph{$k$-means} and \emph{$k$-center}. We sum up the problem-setting differences, known results, and our contribution in \Cref{tab:compar}.

\begin{table}[t]
\centering
\caption{Summary of problem formulations and polynomial-time approximation guarantees. Our new results are presented in the map-consistent column.}
\label{tab:compar}
\small
\renewcommand{\arraystretch}{1.2}
\begin{tabularx}{\linewidth}{@{}l>{\raggedright\arraybackslash\hsize=0.95\hsize}X>{\raggedright\arraybackslash\hsize=1.23\hsize}X>{\raggedright\arraybackslash\hsize=0.82\hsize}X@{}}
\toprule
\textbf{Problem} &
\textbf{label-consistent} \newline \citet{gadekar2025label} &
\textbf{label-consistent} \newline \citet{chakraborty2025clustering} &
\textbf{map-consistent} \newline (this paper) \\
\midrule
\textbf{Mapping} $f$ & $f = \text{id}$ & $f = \text{id}$ & $f : \histC \to \CX$ \\
\textbf{Point assignment} & Points assigned to~\lh & New points assigned freely & Points assigned to~\lh \\
\midrule
\multicolumn{4}{@{}l}{\textbf{Approximation}} \\
\quad $k$-center & 3 & 6 & 3 \\
\quad $k$-median & Not established & \mbox{cost $\le \bigO(\log k)\,(\opt + \HIST)$} & $\beta + 2$ \\
\quad $k$-means & Not established & Not established & $1.95\,\beta + 8.24$ \\
\bottomrule
\end{tabularx}
\end{table}

An alternative perspective is to define consistency through cluster labels rather than explicit center mappings.  In that setting, each point has a label in $\{1,\ldots,k\}$, and two points sharing a label means they belong to the same cluster. This allows centers to move freely without tracking explicit center entities. While intuitive, this label-based view is less general compared with our \LCCMClust formulation, as it does not allow clusters to merge.

\begin{figure}[t]
	\begin{center}
    \includegraphics[width=0.7\linewidth]{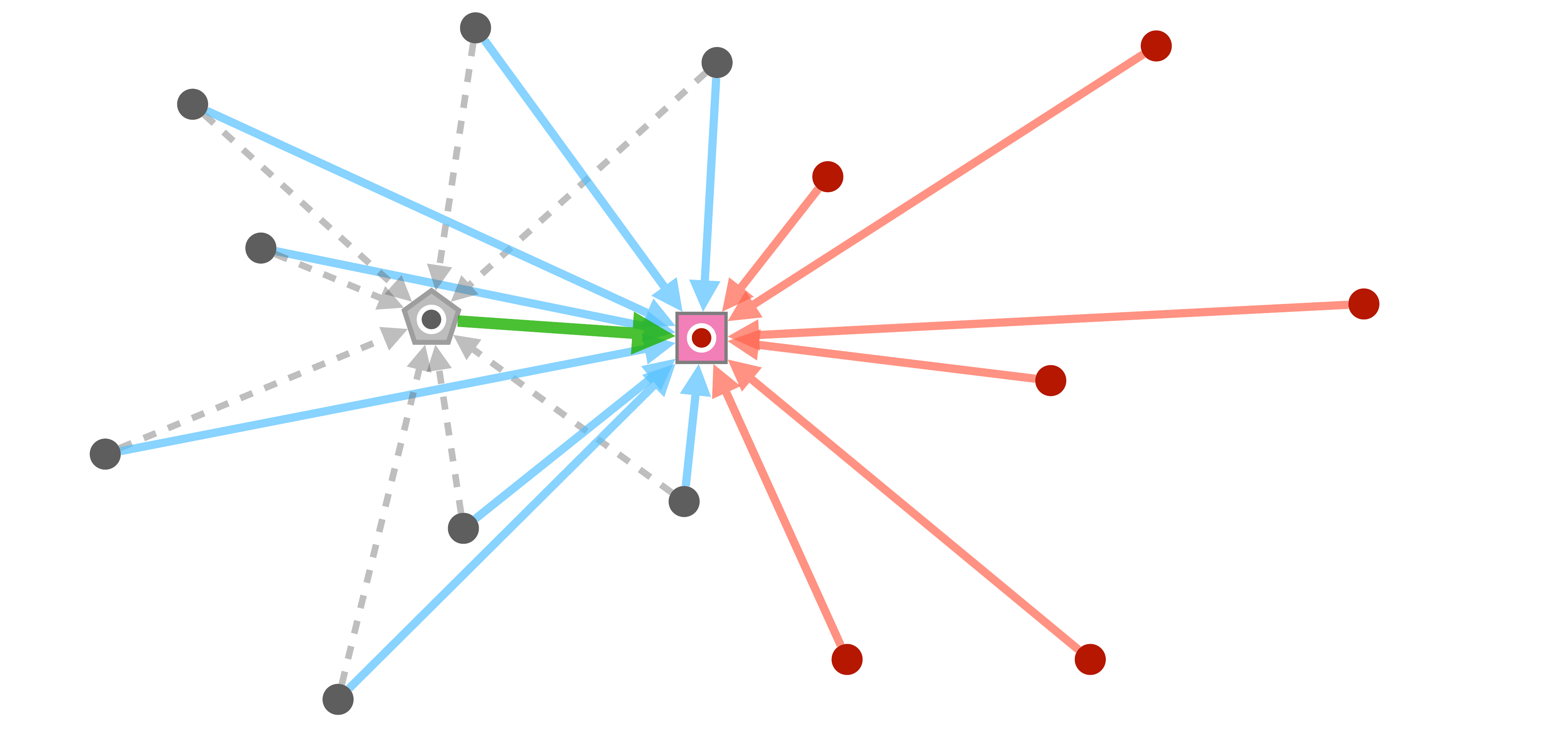}
	\end{center}
    \caption{%
    An illustration of how label-consistent formulations~\citep{gadekar2025label,chakraborty2025clustering} fail under data shift. Black points and gray dashed arrows show the historical assignment to a cluster centered at the gray pentagon, while red points denote incoming data. If the relabeling budget is smaller than the historical cluster size (e.g., 5), existing methods prevent the center from moving and thus miss the shifted structure. \LCCMClust, however, adapts by updating the center mapping.}
    \label{fig:lccompare}
	\vspace{-10pt}
\end{figure}

To motivate our new definition,
\Cref{fig:lccompare} shows an illustration, where the earlier notions~\citep{gadekar2025label,chakraborty2025clustering} perform poorly in capturing the structure of the evolving data, even with just one cluster.

\section{Related work}

This paper connects metric clustering (e.g.,~$k$-median, $k$-means and $k$-center) and low-recourse algorithms on evolving datasets. Since the proposed algorithms turn any $\beta$-approx\-i\-mate solution for classical clustering into a guarantee for \LCCMMed, \LCCMMeans and \LCCMCenter, any progress on standard metric clustering directly translates into improved guarantees for our framework.

\spara{The $k$-median problem.} Metric $k$-median is a fundamental \NP-hard clustering problem introduced by \citet{hakimi1964optimum}. If every point may be chosen as a center, as in our setting, the Max-$k$-Coverage reduction of \citet{guha1999greedy}, adapted to $k$-median by \citet{jain2003greedy}, shows that it cannot be approximated within a factor better than $1+1/e$ unless $\Poly=\NP$ \citep{anand2024separating}. Assuming the Unique Games Conjecture, \citet{anand2024separating} improve this bound to $1.416$. In the supplier version, where the centers must be chosen from a separate set of candidate centers, this reduction gives $1+2/e$ \citep{jain2003greedy,anand2024separating}. 
The first polynomial-time constant-factor approximation algorithm was proposed by
\citet{DBLP:journals/jcss/CharikarGTS02}, while the local-search algorithm of \citet{DBLP:journals/siamcomp/AryaGKMMP04} achieves a deterministic $(3+\varepsilon)$-approximation.
Subsequent algorithms gradually improved this guarantee \citep{li2013approximating,byrka2017improved,gowda2023improved,cohen2023breaching}, up to a randomized $(2+\varepsilon)$-approximation algorithm \citep{cohen20252+}. A recent preprint reports a randomized $1.95$-approximation \citep{buhai2026part1,buhai2026part2}. Since \Cref{thm:betaplustwopolytime} applies to any baseline, such improvements carry over directly to \LCCMMed. When parametrized by $k$, a $(1+2/e+\varepsilon)$-approximation is known, which, for the supplier version, is tight under Gap-ETH \citep{cohen2019tight}. If every point may be chosen as a center,
\citet{anand2024separating} give a $(1.546+\varepsilon)$-approximation.
It is open whether this factor is tight.

\spara{The $k$-means problem.} In Euclidean space, where the centers may be placed anywhere, $k$-means is \NP-hard already for $k=2$ \citep{dasgupta2008hardness}.
In the supplier version, the reduction of \citet{guha1999greedy} shows that metric $k$-means cannot be approximated
within a factor better than $1+8/e$ unless $\Poly=\NP$ \citep{cohen2022johnson}.
\citet{anand2026spectraldualfittingkmeans} give a randomized $(4.9+\varepsilon)$-approximation algorithm for metric $k$-means.
When parametrized by $k$, a $(1+8/e+\varepsilon)$-approximation is known, which is tight under Gap-ETH for the supplier
version \citep{cohen2019tight}.

\spara{The $k$-center problem.} Metric $k$-center seeks to minimize the maximum distance between a point and its assigned center and admits a tight polynomial-time $2$-approximation \citep{gonzalez1985clustering,hochbaum1985best}.

\spara{Low-recourse clustering algorithms.} To study dynamic datasets, low-recourse algorithms aim to maintain stability between successive clustering solutions. This can be enforced through soft constraints, as in evolutionary clustering \citep{chakrabarti2006evolutionary}, where the consistency is incorporated directly into the cost function to smooth cluster transitions over time.
More recently, \citet{lattanzi2017consistent} formalized \emph{consistent clustering}, by bounding the total number of center swaps across time steps. \citet{fichtenberger2021consistent} reduced the number of center swaps for $k$-median to near-optimal, and the model was extended to the fully dynamic setting, in which points can also be deleted \citep{cohen2019fully,forster2025dynamic}. \citet{DBLP:conf/approx/MoseleyNP24} study the consistency of clusters instead of centers, in online $k$-median where each point must be irrevocably assigned to a cluster on arrival.

\section{Preliminaries}

In this section, we introduce our notation and the formal problem definition, and discuss the intuition behind our formulation.

Let $(\CX, \distance)$ be a metric space on $n$ points. For any subset of points $Y \subseteq \CX$ and any point $x \in \CX$, we use $\distance(x, Y)$ to denote the minimum distance from $x$ to any point in $Y$, that is, $\distance(x, Y) = \min_{y \in Y} \distance(x, y)$.

\spara{Clustering representation.} In classic unconstrained $k$-clustering problems, a solution is fully characterized by a set of $k$ centers $C\subseteq \CX$, where the points are implicitly assigned to their nearest center in $C$.
However,
label-consistent clustering formulations \citep{chakraborty2025clustering,gadekar2025label}
impose explicit constraints on label preservation, and a point $x\in \CX$ might not always be assigned to its closest center.
We therefore represent a clustering
by its point-to-center assignment function $\lc: \CX \to \CX$, where the set of open centers is given by its image $\algC =\im(\lc)$
.
A $k$-clustering $\lc$ is constrained to open \emph{at most} $k$ centers (i.e., $|\algC|\le k$). This formulation is mathematically equivalent to requiring exactly $k$ centers, as any solution opening fewer than $k$ centers can be padded with empty dummy centers
without altering the clustering cost.
In short, a $k$-clustering $\lc$ of $\CX$ is formally represented by an assignment function $\lc : \CX \to \CX$ with $|\im(\lc)|\leq k$.

For two $k$-clusterings $\lh$ and $\lc$, the assignment distance
$\clusterDist(\lh, \lc) \coloneqq |\{x \in \CX \mid \lh(x) \neq \lc(x)\}|$ counts the number of points with different labels between the two clusterings.
We can now recall the definition of label-consistent clustering~\citep{gadekar2025label}.

\begin{definition}[\labcons \citep{gadekar2025label}]
\label{def:labconsid}
Fix some  $z \in \reals_{\ge 1}$.
Given a metric space $(\CX,\distance)$, a positive integer $k$, a non-negative integer $b$, and a historical clustering $\lh$ of~$\CX$ with $k$ centers, the \labcons problem seeks to find a $k$-clustering $\lc$ of~$\CX$ that minimizes the cost function
$\cost_{z}(\lc)=\sum_{x\in\CX}\distance(x,\lc(x))^z$,
while ensuring $\clusterDist(\lh,\lc)\leq b$.\footnote{In this paper, we refer to the problem of minimizing
$\cost_z(\lc) := \sum_{x \in \CX} \distance(x, \lc(x))^z$ as $(k,z)$-clustering (primarily $z=1$ for $k$-median and $z=2$ for $k$-means). For $z=\infty$ ($k$-center), we define $\cost_\infty(\lc) := \max_{x \in \CX} \distance(x, \lc(x))$.
}
\end{definition}

In Definition~\ref{def:labconsid}, labels are fixed: changing a center incurs a reassignment cost for all points assigned to it. We relax this hard constraint by introducing a mapping $\map:\histC\to\CX$
that captures the evolution of the centers.
We do not require $\map$ to be a bijection; it can be many-to-one, which allows clusters to merge.
Supporting splits would require mapping one historical center to multiple points, substantially changing the formulation; we leave this as an interesting direction for future work.

\begin{definition}[Distance between two clusterings with center mapping]
\label{definition:clustering-distance}
Let $\lh$ and $\lc$ be two $k$-clusterings over $(\CX,\distance)$. Let $\map:\histC\to\CX$. We define the distance between the two clusterings with mapping $\map$ as
$
\clusterDist_\map(\lh, \lc) \coloneqq |\{x \in \CX \mid \map(\lh(x)) \neq \lc(x)\}|.
$
\end{definition}

We now define our problem.

\begin{definition}[\generalproblem  (\LCCMClust)]
\label{def:generalproblem}
Fix some  $z \in \reals_{\ge 1}$.
Given a metric space $(\CX,\distance)$, a positive integer $k$, a non-negative integer $b$, and a historical clustering $\lh$ of $\CX$ with $k$ centers, the \generalproblem problem seeks to find a $k$-clustering $\lc$ of $\CX$ and a function $\map:\histC\to\CX$ that minimizes the cost function $\cost_z(\lc) = \sum_{x \in \CX} \distance(x, \lc(x))^z$, while ensuring that at most $b$ points get relabeled under $\map$, i.e., $\clusterDist_\map(\lh, \lc) \le b$.
\end{definition}

\spara{Hardness results.} By setting $b=n$, it is easy to see that
\LCCMClust inherits \NP-hardness and inapproximability bounds from classic $(k,z)$-clustering.

In this paper, we focus on the $k$-median objective ($z=1$), where $\cost_1(\lc) = \sum_{x \in \CX} \distance(x, \lc(x))$, and hence use the shorthand $\cost(\cdot)\coloneqq\cost_1(\cdot)$. We write \ourproblem (\LCCMMed) for the special case of \textsc{Map-Consistent $(k,1)$-Clustering}.
We also provide results for  $k$-means ($\cost_2(\lc) \allowbreak=\allowbreak \sum_{x \in \CX} \distance(x, \lc(x))^2$), and  $k$-center ($\cost_\infty(\lc)\allowbreak=\allowbreak \max_{x \in \CX} \distance(x, \lc(x))$), denoted as \LCCMMeans and \LCCMCenter respectively.

\spara{Notation and Conventions.} For a given $z\in \mathbb{R}_{\geq 1}$, we denote an instance of \LCCMClust by $\CI=\consinst$.
A solution pair $(\lc,\map)$
is said \emph{feasible} if $|\algC|\le k$ and $\clusterDist_\map(\lh,\lc)\leq b$, i.e., $\algC$ opens at most $k$ centers and relabels at most $b$ points of the historical clustering~$\lh$ under~$\map$.
We denote by $\opt$ the minimum clustering cost obtainable by any feasible solution for $\CI$, and write $(\lopt,\mapopt)$ for such an optimal feasible clustering.

We assume without loss of generality that $\lh$ opens exactly $k$ centers, and let $\histC = \{h_1,\ldots, h_k\}$ denote the set of historical centers, and let $H_i \coloneqq \{x \in \CX \mid \lh(x) = h_i\}$ be the set of points historically assigned to $h_i$.
For a point $x\in \CX$ and clustering $\lc$,
$\closestx_{\lc}\coloneqq\argmin_{c\in \algC}\distance(x,c)$ denotes a center in $\algC$ closest to~$x$ (ties broken arbitrarily).
Finally, for any center $c\in \CX$, we introduce the regret  $\regret_\lc(x,c) \coloneqq \distance(x,c) - \distance(x,\closestx_\lc)$,
representing  the cost of assigning $x$ to $c$ instead of its closest open center $\closestx_\lc$.

Proofs of statements marked with [$\spadesuit$] are deferred to Appendix~\ref{apx:omittedproofs}.

\section{Polynomial-time algorithm for \texorpdfstring{\LCCMMed}{MC k-median}}
\label{sec:ouralgs}
In this section, we present the main result of this paper, \polyalgnameslong (\polyalgname), a constant-factor approximation algorithm for \LCCMMed in polynomial time.

\Cref{sec:fptkbetaplus2} is intended as a warm-up, where we present \fptalgnameslong
 (\fptalgname),
a $(\beta+2)$-approximation algorithm that runs in \FPT time in~$k$, given a $\beta$-approximate solution for unconstrained $k$-median.
The main contribution of this work is presented in \Cref{sec:poly2plusbeta}, where we present \polyalgname, which yields a $(4 + \varepsilon)$-approximation in polynomial~time.

\subsection{Warm-up: a \texorpdfstring{$(\beta+2)$}{beta+2}-approximation in \texorpdfstring{$\FPT(k)$}{FPT(k)}~time}
\label{sec:fptkbetaplus2}

We introduce \fptalgname, our algorithm for \LCCMMed running in $\FPT(k)$ time. This algorithm is intended as a pedagogical exercise, to introduce necessary machinery for our main result in Section~\ref{sec:poly2plusbeta}.

\begin{theorem}
\label{thm:FPT2beta}
Given an instance $\CI=\consinst$ and a $\beta$-ap\-prox\-i\-mate solution for unconstrained $k$-median on $(\CX,\distance)$, \fptalgname (\Cref{algo:betaplus2FPT:ret}) returns a $(\beta+2)$-approximation for \LCCMMed that runs in $k^{k}\poly(n)$ time.
\end{theorem}

\para{Overview of \fptalgname.}
Let~$\sigma$ be an unconstrained $\beta$-approximate $k$-median solution on $(\CX,\distance)$.
Without loss of generality, the center mapping $\mapopt$ of an optimal solution $(\lopt,\mapopt)$ maps $\histC$ into $\optC$: if $\mapopt(h)\notin\optC$ for some $h\in\histC$, then no point of the historical cluster of~$h$ keeps its label, so redefining $\mapopt(h)$ as any center of $\optC$ does not increase $\clusterDist_{\mapopt}(\lh,\lopt)$ and leaves the cost unchanged.
Consider $\mapopt:\histC\to\optC$, the center mapping of an optimal solution, and let $\pi: \optC \to \betaC$ map every optimal center to its nearest center in $\betaC$, i.e., for any $c^* \in \optC$, $\pi(c^*) \coloneqq \arg\min_{c \in \betaC} \distance(c, c^*)$. By considering~$\nearestmap = \pi\circ \mapopt$, we observe that $\nearestmap$ maps $\histC$ to $\betaC$, and hence can guess $\nearestmap$ in $\FPT(k)$ time.
Once $\nearestmap$ is fixed, we select $S\subseteq \CX$ as the $n-b$ points with the smallest $ \regret_\lbeta(x,\nearestmap(\lh(x)))$ values. We set $\lc(x)=\nearestmap(\lh(x))$ for all $x\in S$, and $\lc(x)=\argmin_{c\in \betaC} \distance(x,c)$ otherwise, and return $(\lc,\nearestmap)$.
Pseudocode for \fptalgname is available in Appendix~\ref{sec:pseudocodeFPT}.

\begin{proof}[Proof of \Cref{thm:FPT2beta}]
Given an instance $\CI =\consinst$ and $\lbeta$ an unconstrained $\beta$-approximate $k$-median solution on $(\CX,\distance)$, consider the solution $(\lc,\map)$ as returned by \Cref{algo:betaplus2FPT:ret}. We start by showing that $(\lc,\nearestmap)$ is a feasible solution. By definition, $\algC \subseteq \betaC$, which implies $|\algC| \leq |\betaC| \leq k$
and $\clusterDist_{\nearestmap}(\lh,\lc) \leq |\CX \setminus S| = b$.
Next, we prove the approximation guarantee.
For any $x\notin S$ it is $\distance(x,\closestx_\lc) = \distance(x, \closestx_\lbeta)$. Hence, the total cost of our algorithm's assignment is
\begin{align*}
\cost(\lc) &= \sum_{x \in S} \distance(x, \nearestmap(\lh(x))) + \sum_{x \notin S} \distance(x, \closestx_\lc)\\
&= \sum_{x \in S} \distance(x, \nearestmap(\lh(x))) + \sum_{x \notin S} \distance(x, \closestx_\lbeta)\\
 &= \sum_{x \in S} \big( \distance(x, \nearestmap(\lh(x))) - \distance(x,\closestx_\lbeta) \big) + \sum_{x \in S} \distance(x,\closestx_\lbeta) + \sum_{x \notin S} \distance(x,\closestx_\lbeta) \\
&= \sum_{x \in S}  \regret_{\lbeta}(x,\nearestmap(\lh(x)))  + \sum_{x \in \CX} \distance(x,\closestx_\lbeta).
\end{align*}
Let $S^*\coloneqq\{x\in \CX \mid \mapopt(\lh(x))=\lopt(x)\}$ be the set of points whose label is preserved by the optimal solution. We assume for now that $|S^*| = n - b$, and discuss below how to remove this assumption. Since $S=\argmin_{S'\subseteq \CX: |S'|=n-b} \sum_{x\in S'}\regret_\lbeta(x,\nearestmap(\lh(x)))$,  we have
\begin{align*}
\cost(\lc) &\le \sum_{x \in S^*} \regret_{\lbeta}(x, \nearestmap(\lh(x))) + \sum_{x \in \CX} \distance(x,\closestx_\lbeta)\\
 &= \sum_{x \in S^*} \regret_{\lbeta}(x, \nearestmap(\lh(x))) + \left( \sum_{x \in S^*} \distance(x,\closestx_\lbeta) + \sum_{x \notin S^*} \distance(x,\closestx_\lbeta) \right) \\
&= \sum_{x \in S^*} \distance(x, \pi(\lopt(x)))  + \sum_{x \notin S^*} \distance(x,\closestx_\lbeta)\\
&\leq \sum_{x \in S^*}  \big( \distance(x,\lopt(x)) + \distance(\lopt(x),\pi(\lopt(x)))\big)  + \sum_{x \notin S^*} \distance(x,\closestx_\lbeta),
\end{align*}
where the second equality follows from the definition of the regret and from $\nearestmap(\lh(x))=\pi(\lopt(x))$ for $x\in S^*$.

Next, $\distance(\lopt(x), \pi(\lopt(x)))\leq \distance(\lopt(x),\closestx_{\lbeta})$, as $\pi(\lopt(x))$ minimizes the distance between $\lopt(x)$ and any center of $\betaC$, and both $\closestx_{\lbeta}$ and $\pi(\lopt(x))$ are in \betaC.
Hence,
\begin{equation*}
    \distance(\lopt(x), \pi(\lopt(x)))\leq  \distance(\lopt(x),\closestx_{\lbeta}) \leq  \distance(\lopt(x),x) + \distance(x,\closestx_{\lbeta}).
\end{equation*}

Therefore, we have
\begin{align*}
\cost(\lc) &\le \sum_{x \in S^*} \big( 2\distance(x, \lopt(x)) + \distance(x, \closestx_{\lbeta}) \big) + \sum_{x \notin S^*} \distance(x,\closestx_\lbeta) \\
&= 2\sum_{x \in S^*} \distance(x, \lopt(x))  +  \sum_{x \in \CX} \distance(x,\closestx_\lbeta)
\leq (2+\beta)\,\opt,
\end{align*}
where in the last inequality we used that $\lbeta$ is a $\beta$-approximate solution for unconstrained $k$-median, whose optimal cost is at most~$\opt$.
\end{proof}

\para{Remark.} For ease of exposition, we assumed earlier that $|S^*|= n-b$. In general, $|S^*|$ can be larger than $n-b$. In this case, we pick any $S'^*\subseteq S^*$ with $|S'^*| = n-b$. The analysis remains unchanged.

\subsection{A \texorpdfstring{$(4+\varepsilon)$}{4+eps}-approximation in polynomial time}
\label{sec:poly2plusbeta}

In this section, we present \polyalgnameslong (\polyalgname), a poly\-nomial-time algorithm that, given an unconstrained $\beta$-approx\-i\-mate clustering solution \lbeta on $(\CX,\distance)$, returns a $(\beta+2)$-approximate solution for \LCCMMed.

\begin{theorem}
\label{thm:betaplustwopolytime}
Given an instance $\CI=\consinst$ and a $\beta$-approximate solution for unconstrained $k$-median on $(\CX,\distance)$, \polyalgname (\Cref{alg:polytimeapprox}) returns a $(\beta+2)$-approximation for \LCCMMed that runs in $\bigO(n\,(b+k\log n))$ time.
\end{theorem}

Before presenting \polyalgname and proving \Cref{thm:betaplustwopolytime}, we will state \Cref{cor:4epsapprox,cor:5epsapprox}, which are the main results of this paper.

\begin{corollary}
\label{cor:4epsapprox}\restatemarker
There exists a randomized polynomial-time algorithm for \LCCMMed that returns a $(4+\varepsilon)$-approximate solution with high probability.
\end{corollary}
\begin{corollary}
\label{cor:5epsapprox}\restatemarker
There exists a polynomial-time deterministic $(5+\varepsilon)$-approximation algorithm for \LCCMMed.
\end{corollary}

\para{Overview of \polyalgname.} To achieve a polynomial-time running time, we bypass the exponential ``guessing'' of \fptalgname by noticing that one can compute a pair $(\hat{\map},\hat{S})$ minimizing the total reassignment regret over all valid choices of $(f,S)$ in polynomial time.

For a historical cluster $H_i$, a center $c\in \betaC$, and an index $m\in\{0,\ldots,|H_i|\}$, we define $\Gamma_{\lbeta,i}(c, m) \subseteq H_i$ to be the subset of $m$ points in~$H_i$ that have the smallest regret $\regret_{\lbeta}(x, c)$, with ties broken arbitrarily.
We then define $\zeta_{\lbeta,i}(c, m) = \sum_{x \in \Gamma_{\lbeta,i}(c, m)} \regret_{\lbeta}(x, c)$ as the minimum cumulative regret of reassigning the $m$ ``best-fitting'' points of $H_i$ to~$c$. We can then define the best cost and center possibly achievable given $\sigma$ by reassigning $m$ points in historical center $i$, i.e.,
\begin{align*}
\bestcost_{\lbeta,i}(m) &= \min_{c \in \betaC} \zeta_{\lbeta,i}(c, m), \text{ and} \\
\bestcenter_{\lbeta,i}(m) &= \arg\min_{c \in \betaC} \zeta_{\lbeta,i}(c, m).
\end{align*}

\polyalgname works in three phases:

\spara{($i$) Regret pre\-computation}:
For every historical cluster $H_i$ and candidate center $c \in \betaC$, it sorts the data points by their assignment regret $\regret_\lbeta(x, c) = \distance(x, c) - \distance(x,\closestx_\lbeta)$ and calculates the prefix cumulative regrets $\zeta_{\lbeta,i}(c, j)$ to determine the minimum cost profile $\bestcost_{\lbeta,i}(j)$ for preserving exactly $j$ historical labels.

\spara{($ii$) Minimum-Cost \mckplong formulation}: Keeping at most~$b$ label changes is equivalent to preserving at least $n - b$ historical assignments. We construct and solve an instance of \mckplong to compute how many points $m_i$ to preserve from each historical cluster $H_i$ in order to minimize the total regret.

\spara{($iii$) Assignment}: In the final phase, the algorithm computes the mapping $\hat{\map}(h_i)=\bestcenter_{\lbeta,i}(m_i)$ and defines $\hat{S}$, the set of at least $n-b$ points with the smallest regret value. We set $\lc(x)=\hat{\map}(\lh(x))$ for all points $x\in \hat S$, and $\lc(x)=\argmin_{c\in \betaC}\distance(x,c)$ for $x \notin \hat{S}$. If the historical clustering $\lh$ is cheaper than $\lc$, the algorithm returns $(\lh,\text{id})$ instead.

\begin{algorithm}[t]
\caption{\polyalgnameslong (\polyalgname )}\label{alg:polytimeapprox}
\begin{algorithmic}[1]
\Require An instance $\consinst$ of \LCCMMed, a $\beta$-approximate solution~$\lbeta$ for unconstrained $k$-median on $(\CX,\distance)$
\Ensure $(\lc, \hat{\map}) $ a $(\beta+2)$-approximate solution in polynomial time
\For{each $i \in \{1, \dots, k\}$}
    \For{each center $c \in \betaC$}
        \State Sort points $x \in H_i$ in ascending order of $\regret_\lbeta(x, c)$.
        \For{$j \gets 0$ to $|H_i|$}
            \State $\Gamma_{\lbeta,i}(c, j) \gets \text{the first } j \text{ elements of the sorted } H_i$
            \State $\zeta_{\lbeta,i}(c, j) \gets \sum_{x \in \Gamma_{\lbeta,i}(c, j)} \regret_\lbeta(x, c)$ \Comment{cumulative regret}
        \EndFor
    \EndFor
    \For{$j \gets 0$ to $|H_i|$}
        \State $\bestcost_{\lbeta,i}(j) \gets \min_{c \in \betaC} \zeta_{\lbeta,i}(c, j)$
    \EndFor
\EndFor
 \State $J_1, \dots, J_k\gets\emptyset,\dots,\emptyset$. \Comment{Minimum-Cost \mckp instance}
\State For all $i\in \{1,\ldots,k\}$, add items $j \in \{0, \dots, |H_i|\}$ inside each class $J_i$ with weight $w_{ij} = |H_i| - j$ and cost $c_{ij} =  \bestcost_{\lbeta,i}(j)$.
\State $\mathbf{m} = (m_1, \dots, m_k) \gets \textsc{SolveMinCostMCKP}(J, \mathbf{w}, \mathbf{c}, b)$\State $\hat{\map}(h_i) \gets \bestcenter_{\lbeta,i}(m_i)$ for all $i \in \{1, \dots, k\}$.
\State $\hat{S} \gets \bigcup_{i=1}^k \Gamma_{\lbeta,i}(\hat{\map}(h_i), m_i)$ \Comment{preserved assignments}
\State$\lc\gets
\begin{cases}
        \hat{\map}(\lh(x)), & \text{if } x \in \hat{S}\\
        \argmin_{c\in \betaC}\distance(x,c), & \text{if } x \notin \hat{S}
    \end{cases}$
\If{$\cost(\lh) < \cost(\lc)$} \Comment{keep HIST if it is cheaper}
    \State $(\lc, \hat{\map}) \gets (\lh, \text{id})$
\EndIf
\State \textbf{return} $(\lc, \hat{\map})$
\end{algorithmic}
\end{algorithm}

\smallskip
We present the pseudocode of \polyalgname in \Cref{alg:polytimeapprox}.

Before proving \Cref{thm:betaplustwopolytime}, we first show that we can compute $\mathbf{m}=(m_1,\ldots,m_k)$, the number of assignments to preserve in each historical cluster $H_i$  minimizing the total regret, by solving an instance of \mckplong.

\begin{definition}[The Minimum-Cost \mckplong Problem (\mckp)]
We are given a knapsack capacity $W \ge 0$ and $k$ mutually exclusive item classes $\{J_1,\ldots,J_k\}$. Each item $j \in J_i$ in class $i$ is associated with a weight $w_{ij} \ge 0$ and a cost $c_{ij} \ge 0$. The objective is to select exactly one item index $s(i)$ from each class $i$ to
minimize the total cost $\sum_{i=1}^k c_{i, s(i)}$, subject to the capacity constraint $\sum_{i=1}^k w_{i, s(i)} \leq W$.
\end{definition}
This is the classical multiple-choice knapsack problem~\citep{sinha1979multiple,kellerer2004knapsack}, stated with costs instead of profits.

\begin{theorem}
\label{thm:solveMCKP}
    Minimum-Cost \mckp with integer weights can be solved via dynamic programming in $\bigO(N(W+1))$ time, with $N=\sum_i|J_i|$ the total number of items.
\end{theorem}
\begin{proof}
We adapt the standard dynamic programming approach for \mckp (see, e.g., \citealp{DUDZINSKI19873}): we let $D_i(t)$ denote the minimum cost of selecting one item from each of the first $i$ classes with total weight at most $t$, with $D_0(t) = 0$ for $t \geq 0$. The recurrence is then given by $ D_i(t) = \min_{j \in J_i: w_{ij} \le t} (c_{ij} + D_{i-1}(t - w_{ij}))$, and the optimal solution given by $D_k(W)$. Evaluating this recurrence across the $W+1$ capacity states $t=0,\ldots,W$ for all $N$ items takes $\bigO(N(W+1))$ time.
\end{proof}
Given problem instance $\CI$ and a $\beta$-approximate solution \lbeta, we construct the following Minimum-Cost \mckp instance. Each historical cluster $H_i$ acts as a class $J_i$ and each class $J_i$ will have $|H_i|+1$ items, where $w_{ij}=|H_i| - j$ and $c_{ij}=\bestcost_{\lbeta,i}(j)$.
In other words, picking item $j$ from class $i$ represents preserving $j$ labels from historical cluster $i$. In our setting, $N = \sum_i (|H_i|+1) = n+k$ and $W=b$. Now, we solve the \mckp instance
(Theorem \ref{thm:solveMCKP}) to get the optimal assignment choice~$s^*$, and define $\mathbf{m}=(s^*(1),\ldots,s^*(k))$. We show in \Cref{lem:optimalityhatfS} that $\hat{\map},\hat{S}$ as defined in \Cref{alg:polytimeapprox} minimize the total assignment regret.

\begin{lemma}
\label{lem:optimalityhatfS}\restatemarker
Let $\mathbf{m}=(m_1,\ldots,m_k)$ be an optimal solution to the Minimum-Cost \mckp instance. Define the mapping $\hat{\map}$ by $\hat{\map}(h_i)=\bestcenter_{\lbeta,i}(m_i)$ for each $h_i \in C_\psi$, and let $\hat{S}=\bigcup_{i=1}^k \Gamma_{\lbeta,i}(\hat{\map}(h_i),m_i)$. Then, the pair $(\hat{\map}, \hat{S})$ globally minimizes the total reassignment regret over all valid mappings $\map:\histC\to\betaC$ and subsets $S$ with $|S| \ge n-b$, that is,
\[
\sum_{x\in \hat{S}}\regret_\lbeta(x,\hat{\map}(\lh(x)))=\min_{\map,\, S:\,|S|\geq n-b}\sum_{x\in S}\regret_\lbeta(x,{\map}(\lh(x))).
\]
\end{lemma}

We can now finish the proof of  \Cref{thm:betaplustwopolytime}.
\begin{proof}[Proof of \Cref{thm:betaplustwopolytime}]
First, notice that  $|\algC|\leq|\betaC|\leq k$.
Second, we reassign at most $b$ points, as we only reassign points $x\notin \hat S$, and $|\hat S|\geq n-b$.
We show the approximation guarantee. Let $\nearestmap=\pi\circ\mapopt$.
\begin{align*}
\cost(\lc) &= \sum_{x \in \hat{S}} \distance(x, \hat{\map}(\lh(x))) + \sum_{x \notin \hat{S}} \distance(x,\closestx_\lbeta)\\
&= \sum_{x \in \hat{S}}\regret_\lbeta(x,\hat{\map}(\lh(x))) + \sum_{x \in \CX} \distance(x,\closestx_\lbeta) \\
&\leq \sum_{x \in {S^*}}\regret_\lbeta(x,\nearestmap(\lh(x))) + \sum_{x \in \CX} \distance(x,\closestx_\lbeta) && \text{(by \Cref{lem:optimalityhatfS})}\\
&\leq (2+\beta) \opt && \text{(as in \Cref{thm:FPT2beta})}
\end{align*}
If \polyalgname returns $(\lh,\text{id})$ instead, this solution is feasible, since no point is relabeled, and its cost is lower than $\cost(\lc)$, so the bound still holds.
Regarding the running time, we bound separately each phase:

\spara{($i$)~Regret pre\-computation:} Sorting each historical cluster $H_i$ for all $k$ candidate centers and computing prefix regret sums takes time $\sum_{i=1}^k \mathcal{O}(k|H_i|\log|H_i|) = \mathcal{O}(kn\log n)$.

\spara{($ii$)~MCKP solver:} Constructing and solving the \mckp instance takes time $\bigO((n+k)(b+1))$ (\Cref{thm:solveMCKP}).

\spara{($iii$)~Assignment:} Constructing $\hat{S}$, evaluating the closest baseline center for the $b$ unpreserved points, and comparing the cost with that of $\lh$ takes time $\mathcal{O}(n + bk) = \mathcal{O}(nk)$.
Summing yields overall time $\mathcal{O}(nb + kn\log n)$.
\end{proof}

\para{Remark on the running time.} We note that the $\bigO(nb)$ overhead in the running time is due to the dynamic programming for solving the \mckp instance. This overhead can be removed at the cost of an additional $(1+\varepsilon)$ factor by applying classical FPTAS techniques for knapsack problems~\citep{Lawler79} to the Minimum-Cost \mckp used in \Cref{alg:polytimeapprox}. The adaptation is straightforward: let $R^*$ be the optimal regret, and let $\theta$ be the smallest threshold for which $\sum_{i=1}^k \max\{j:c_{ij}\le\theta\} \geq n-b$ (i.e., greedily preserving points of regret at most $\theta$ such that at least $n-b$ labels are preserved). Notice that $\theta\leq R^*$, and that this solution is feasible by construction, and has regret at most $k\theta$. Therefore $\theta\leq R^*\leq k\theta$ (notice that if $\theta=0$, then $R^*=0$ and we found an optimal solution). Let $\varepsilon>0$ and $\kappa=\varepsilon\theta/k$. We create a new instance of Minimum-Cost \mckp by discarding any items with $c_{ij}>k\theta$ (since they cannot appear in an optimal solution). This new instance has at most $k\theta/\kappa=k^2/\varepsilon$ distinct cost values.  Let $\widetilde c_{ij}=\lfloor c_{ij}/\kappa\rfloor$ be the costs rounded down to a multiple of $\kappa$,  $Q=\lfloor k\theta/\kappa\rfloor=\bigO(k^2/\varepsilon)$. We define $D_i(t)$ as the minimum total weight achievable by selecting one item from each of the first $i$ classes with total rounded cost exactly $t$. The recurrence is $D_i(t)=\min_{j\in J_i:\,\widetilde c_{ij}\le t}(D_{i-1}(t-\widetilde c_{ij})+w_{ij})$.
We choose the smallest $t$ such that $D_k(t)\le b$, and recover the corresponding item choices. This dynamic program takes $\bigO(NQ)$ time, where $N=n+k$, yielding $\bigO(nk^2/\varepsilon)$ time independently of $b$.

\section{Extensions and parameterized algorithms}
In this section, we present extensions of our main result and improved bounds for \FPT algorithms.
In \Cref{sec:kmeans}, we
present an approximation algorithm for \LCCMClust, yielding in particular a constant-factor approximation for \LCCMMeans. In \Cref{sec:2epsinFPT}, we present an improved $(2+\varepsilon)$-approximation for \LCCMMed in $\FPT$ time with respect to $k$ and $\varepsilon$, which we extend to \LCD in \Cref{sec:fptForfid}.

\subsection{Extension to \texorpdfstring{\LCCMClust}{MC (k,z)-clustering}}
\label{sec:kmeans}
Here, we show that the
techniques developed in
\Cref{sec:ouralgs} can be adapted to yield a constant-factor approximation algorithm for general \LCCMClust (\Cref{def:generalproblem}) in polynomial time.

\begin{theorem}
\label{thm:generalClustering}\restatemarker
Fix some  $z \in \reals_{\ge 1}$. Given an instance $\CI=\consinst$, and a $\beta$-approximate solution for unconstrained $(k,z)$-clus\-ter\-ing on $(\CX,d)$, there is an algorithm that runs in $\bigO(n\,(b+k\log n))$ time and computes a $\left( 4.34^{z-1} + 3.9^{z-1} + 1.95^{z-1}\beta \right)$-approximate solution for \generalproblem.\footnote{We did not attempt to optimize the constants.}
\end{theorem}

Setting $z = 2$ in \Cref{thm:generalClustering} yields the following result for \LCCMMeans.

\begin{corollary}
Given an instance $\CI=\consinst$, and a $\beta$-approximate solution for unconstrained $k$-means on $(\CX,\distance)$, there is an algorithm that computes a $(1.95\,\beta + 8.24)$-approximate solution for \LCCMMeans in $\bigO(n\,(b+k\log n))$ time.
\end{corollary}

\subsection{Improved \texorpdfstring{$(2+\varepsilon)$}{2+eps}-approximation in \texorpdfstring{$\FPT$}{FPT} time}
\label{sec:2epsinFPT}
In~\Cref{sec:fptkbetaplus2}, we presented an \FPT algorithm  as a warm-up to prepare the exposition of \polyalgname. In this section, we show a better approximation factor in \FPT time, namely a $(2+\varepsilon)$-approximation.

\begin{theorem}
\label{thm:fptapx}
There is an algorithm that, given an instance $\CI=\consinst$ of \ourproblem and constants $\delta \in (0,1)$ and $\varepsilon \in (0,1/2]$, with probability $1-\delta$, returns a feasible solution to $\CI$ with cost at most $(2+\varepsilon)$ times the optimal cost of $\CI$ in time $\FPT(k,\varepsilon)$.
\end{theorem}

Our algorithm for~\Cref{thm:fptapx} is based on the sampling procedure from~\citet{DBLP:journals/mst/CzumajS10}.
The pseudocode is shown in~\Cref{alg:fptapx}.
Before we prove the correctness of~\Cref{alg:fptapx}, we need the following definitions and facts.
For the instance $\CI$, fix some optimal solution $\phi^*$ with cost $\opt$. Let the corresponding optimal centers be $O^*=\{o^*_1,\dots, o^*_k\}$ with corresponding clusters $\Pi^*=\{\pi^*_1,\dots, \pi^*_k\}$.
For an optimal cluster $\pi^*_i \in \Pi^*$, let $\cost(\pi^*_i) = \sum_{x \in \pi^*_i} d(x,o^*_i)$.
\begin{definition}[Core and \ecore of $\pi^*_i$]\label{def:core}
    For an optimal cluster $\pi^*_i \in \Pi^*$, we define the \emph{core of $\pi^*_i$} as
    \[
        \core(\pi^*_i) = \{ x \in \pi^*_i \mid d(x,o^*_i) \le (1+\varepsilon/2) \cost(\pi^*_i)/|\pi^*_i|
        \}.
    \]

Similarly, we define the {\ecore} of $\pi^*_i$ as
    \[
        \ecore(\pi^*_i) = \{ x \in \CX \mid d(x,\core(\pi^*_i)) \le \frac{\varepsilon\opt}{2k|\pi^*_i|}
        \}.
    \]
\end{definition}

The following lemma bounds the size of a core.

\begin{lemma}[\citealp{DBLP:journals/mst/CzumajS10}]\label{lem:coreize}\restatemarker
    For $\pi^*_i \in \Pi^*$,
    it holds
    $|\core(\pi^*_i)| \ge (\frac{\varepsilon}{2+\varepsilon})|\pi^*_i|$.
\end{lemma}

The next lemma bounds the cost of a solution whose centers belong to {\ecore}s.
 We say that $C\subseteq \CX$ of size at most $k$ is a \emph{leader set} of $\Pi^*$ if for every $i \in [k]$, there exists a $c_i \in C$ such that $c_i\in \ecore(\pi^*_i)$.
For a set $C\subseteq\CX$ of size at most $k$, let $\cost(C,\CI)$ denote the minimum cost of an assignment of the points in $\CX$ to $C$ with at most $b$ relabelings under some mapping $\map:\histC\to C$.

\begin{lemma}\label{lem:costofecore}
    For any leader set $C$ of $\Pi^*$, $\cost(C,\CI) \le (2+\varepsilon)\opt$.
\end{lemma}
\begin{proof}
    Let $c_i \in C$ be such that $c_i \in \ecore(\pi^*_i)$.
    Then note that the cost of an optimal assignment of points to $C$ with at most $b$ relabelings is upper bounded by the cost of clustering induced by the optimal solution to $C$. Hence,
    \begin{align*}
        \cost(C,\CI) &\le \sum_{i \in [k]} \sum_{x \in \pi^*_i} d(x,c_i) \le \sum_{i \in [k]} \sum_{x \in \pi^*_i} (d(x,o^*_i) + d(c_i,o^*_i))\\
       &\le \opt +  \sum_{i \in [k]} |\pi^*_i| \big((1+\varepsilon/2) \frac{\cost(\pi^*_i)}{|\pi^*_i|} + \frac{\varepsilon \opt}{2k|\pi^*_i|}\big)\\
        &=(2+\varepsilon)\opt\qedhere
    \end{align*}
\end{proof}

Finally, we need the following lemma that says that, given a candidate center set $T$, we can find in polynomial time an optimal-cost assignment of points in $\CX$ to $T$ with at most $b$ relabelings.
\begin{lemma}\label{lem:optasgn}\restatemarker
Let $\CI=\consinst$ be an instance of \ourproblem and let $T \subseteq \CX$ be a multiset of size at most $k$ with mapping $f: \histC \to T$. Then, in time polynomial in $|\CI|$, one can find an optimal-cost assignment of points in $\CX$ to $T$ with at most $b$ relabelings under~$f$.
\end{lemma}

\begin{algorithm}[t]
\caption{$(2+\varepsilon)$-FPT approximation}\label{alg:fptapx}
\begin{algorithmic}[1]
\Require An instance $\CI = \consinst$ of \LCCMMed, $\delta \in (0,1)$, and $\varepsilon \in (0,1/2]$.
\Ensure $(\lc, \hat{\map})$ a $(2+\varepsilon)$-approximate solution w.p. $1-\delta$
\State $\widetilde{\opt} \gets$ cost of a $5$-approximate solution for $\consinst$ \Statex \Comment{\Cref{cor:4epsapprox} with $\varepsilon = 1$}
\State $\lambda = \widetilde{\opt}/10, N = \lceil \log_{1+\varepsilon} n\rceil$
\State $T \gets \emptyset$, $\rho = 10 \ln(2Nk/\delta)$
\For{each $j \in \{1,\dots, N\}$}
	\State $T_j \gets \emptyset, \ell_j =  (1+\varepsilon)^j$
	\For{$x \in \CX$}
		\If{$d(x,T_j) > \frac{\varepsilon \lambda}{k \ell_j}$}
			\State add $x$ to $T_j$ with probability $\min\{1,{\rho}/{(\varepsilon \ell_j)}\}$
		\EndIf
	\EndFor
	\State $T \gets T \cup T_j$
\EndFor
\If{$|T| > {25\rho k N}/{\varepsilon^2}$}
	\State \textbf{fail}
\EndIf
\State \Return \textsc{FindBestSolution}$(\CI, T)$\Statex\Comment{Appendix~\ref{sec:pseudoFindBestSolution}, \Cref{alg:bestsol}}\label{alg:line:findbestsol}
\end{algorithmic}
\end{algorithm}

\spara{Correctness:} First, we show in the following lemma that the set $T$ constructed by the algorithm is small.
\begin{lemma}\label{lem:sizeoft}\restatemarker
With probability at least $1-\delta/2$, it holds that $|T|\le \frac{25\rho k N}{\varepsilon^2}$, where $N=\lceil \log_{1+\varepsilon}n\rceil$, as defined in the algorithm. Hence, \Cref{alg:fptapx} does not fail with probability at least $1-\delta/2$.
\end{lemma}
Next, we show that $T$ contains a leader set of $\Pi^*$.

\begin{lemma}\label{lem:leadersetint}\restatemarker
With probability at least $1-\delta/2$, there exists $L \subseteq T$ such that $L$ is a leader set of $\Pi^*$, i.e., for every $i \in [k]$, there exists $s \in L$ such that $s \in \ecore(\pi^*_i)$.
\end{lemma}

The above two lemmas imply that, with probability at least $1-\delta$, the algorithm constructs $T$ containing a leader set of $\Pi^*$. With this guarantee, it invokes~\Cref{alg:bestsol}, which enumerates all $k$-multisets $S$ of $T$ and all mappings $\map:\histC\to S$, and returns the cheapest solution, computed with~\Cref{lem:optasgn}.
The guarantee of the solution returned by~\Cref{alg:fptapx} then follows from~\Cref{lem:costofecore}, finishing the proof.

\spara{Running time:}
The running time of~\Cref{alg:fptapx} is dominated by~\Cref{alg:bestsol}, since its
other steps
take $n^{\bigO(1)}$ time due to the polynomial-time algorithm of~\Cref{cor:4epsapprox}. For~\Cref{alg:bestsol}, the running time is bounded by $k^k\binom{|T|+k-1}{k}n^{\bigO(1)}$, which is bound\-ed by $\left(\bigO\left(\frac{k^3\log^2k \cdot \log(k/\varepsilon)}{\varepsilon^3}\right) \right)^k  n^{\bigO(1)}$, since $|T| =\bigO\left( \frac{k\log^2 n \log(k/\varepsilon)}{\varepsilon^3}\right)$.%
\footnote{This follows using the fact that $(\log n)^{ak} \le n (\bigO(k\log k))^{ak}$, for any $a\ge 1$.}

\subsection{An \texorpdfstring{$\FPT$}{FPT} algorithm  for \texorpdfstring{\LCD}{Label Consistent k-median}}
\label{sec:fptForfid}

In this section, we adapt the framework of \Cref{sec:2epsinFPT} to yield results for the special case where $f$ is constrained to be the identity function, recovering the original \LCD problem (\Cref{def:labconsid}).

\begin{theorem}
\label{thm:fid2FPT}\restatemarker
There is an algorithm that, given an instance $\CI=\consinst$ of \LCD and constants $\delta \in (0,1)$ and $\varepsilon \in (0,1/2]$, with probability $1-\delta$, returns a feasible solution to $\CI$ with cost at most $(2+\varepsilon)$ times the optimal cost of $\CI$ in time~$\FPT(k,\varepsilon)$.
\end{theorem}
The algorithm is essentially the same as~\Cref{alg:fptapx}, except that it guesses the historical centers retained by the optimal solution and then finds leaders only for the other optimal centers. The details are given in Appendix~\ref{apx:prooffid}.

\section{Empirical evaluation}
In the following, we provide a description of the implementation of the algorithms, experimental setup, and results.
The code is available as a GitHub repository.%
\footnote{\url{https://github.com/Timres42/MapConsistentKClustering}}

\subsection{Experimental setting}

\spara{\fid and Baseline.} Finding an algorithm to compare our method against is not straight\-forward, as existing algorithms for label-consistency do not directly translate to our setting. While there exist practical algorithms for \LCC, that is not the case for \LCD. Although \citet{chakraborty2025clustering} propose a $\bigO((\log k)(\opt + \HIST))$ guarantee, their objective function is meaningful in a setup where new points can be reassigned freely. In our setting, where all points are assigned in the historical clustering, our results are incomparable to their guarantee.

Therefore, to benchmark \polyalgname, we compare our approach against several other informative algorithms. First, for each instance, we compute an optimal $k$-median solution, which ignores both the historical clustering and the budget~$b$. This solution quantifies the \emph{price of consistency}, and we report all costs relative to its cost.

Second, for $k \in \{5,10\}$ on all datasets and for $k = 20$ on \wildfire and \onlineretail, we compare against \OPTMC, an optimal solver for the instances that \polyalgname aims to solve. The comparison of these two algorithms shows how much better \polyalgname performs empirically than its proven approximation guarantee of $4+\varepsilon$. Last, we compare against \fid, a polynomial-time heuristic, and \OPTFID, an optimal solver, that both restrict the mapping to be the identity ($\map = \text{id}$), allowing us to evaluate the benefit of introducing flexible center mappings. Comparing \polyalgname with \fid shows this benefit for two heuristics, and comparing \polyalgname with \OPTFID shows whether a heuristic with flexible mappings can outperform the exact solution without them. \polyalgname and \fid both rely on a \baseline to compute an unconstrained $k$-median clustering $\lbeta$, towards which they move within the budget~$b$. We consider two definitions of \baseline. The first runs unconstrained \kmedianpp (ignoring the budget constraint $b$), followed by a post-processing step that selects the optimal center per cluster. The second returns the optimal $k$-median solution of the instance, that is, the solution we compare against. In both cases, \baseline is computed once per instance and given to both \polyalgname and \fid. This ensures that both methods start from the same unconstrained solution, so that differences between them are caused by the mapping~$\map$. Furthermore, at the first time step, the clustering computed by \baseline serves as the starting point of all algorithms (see below). The two definitions serve different purposes. The \kmedianpp variant reflects the practical use of \polyalgname, in which computing an optimal $k$-median solution in every time step is too expensive. The optimal variant removes the error of the heuristic, which \polyalgname inherits. Therefore, with the optimal \baseline, a remaining gap between \polyalgname and \OPTMC is caused by \polyalgname itself and not by the clustering given as input. The description of the practical implementation of \fid, \baseline and the optimal algorithms is deferred to~\Cref{apx:experiments}.

\spara{Evolution setup.} Let $\Tilde{\CX} = \Tilde{\CX}_1,\ldots,\Tilde{\CX}_t$ be the temporal dataset, where each $\Tilde{\CX}_i$ has size $n_i$. We iteratively modify $\Tilde{\CX}$ slightly to obtain the temporal dataset $\CX = \CX_1,\ldots,\CX_t$ on which the algorithms~run. We analyze two settings, which differ in whether the algorithms solve separate instances or share one instance.

Let $\phi_i^\fid$ and $\phi_i^\polyalgname$ denote the clusterings computed by $\fid$ and $\polyalgname$, respectively, on $\CX_i$. In the \emph{separate} setting, both algorithms carry their own clustering through time. Since the corresponding center sets $C_{\phi_i^\fid}$ and $C_{\phi_i^\polyalgname}$ are generally not contained in $\Tilde{\CX}_{i+1}$, we explicitly add these centers in the next slice, defining $\CX_{i+1} \coloneqq \Tilde{\CX}_{i+1} \mathbin{\cup} C_{\phi_i^\fid} \mathbin{\cup} C_{\phi_i^\polyalgname}$. This ensures the past centers remain available and prevents trivializing the experiments by allowing centers to move for free. The historical clusterings $\psi_{i+1}^\fid$ and $\psi_{i+1}^\polyalgname$ are then computed by assigning each point in $\CX_{i+1}$ to its closest center in $C_{\phi_i^\fid}$ and $C_{\phi_i^\polyalgname}$, respectively. Thus, \polyalgname and \fid solve instances with the same points but with their own historical clusterings, and \OPTMC and \OPTFID solve the instances of \polyalgname and \fid, respectively. In the \emph{shared} setting, only the centers of \polyalgname are added, that is, $\CX_{i+1} \coloneqq \Tilde{\CX}_{i+1} \mathbin{\cup} C_{\phi_i^\polyalgname}$, and all algorithms solve the instance of \polyalgname with historical clustering $\psi_{i+1}^\polyalgname$.

The two settings answer different questions. The separate setting shows how each algorithm performs when it starts from its own previous clustering, as it would in practice. The shared setting compares all algorithms on identical instances, so that differences in cost are caused by the algorithms alone. In particular, since every solution with $\map = \text{id}$ is also a feasible solution with a flexible mapping, the cost of \OPTMC is at most the cost of \OPTFID in every time step of the shared setting. At the first time step, we set $\CX_1 \coloneqq \Tilde{\CX}_1$ and run \baseline. We use the resulting clustering as both $\phi_1^\fid$ and $\phi_1^\polyalgname$ when computing the historical clusterings for the second time step.

\spara{Datasets and parameters.} We use five real-world temporal datasets: \twitter \citep{twitter_geospatial_data_1050}, \power \citep{individual_household_electric_power_consumption_235}, \onlineretail \citep{online_retail_352}, \uber \citep{fivethirtyeight2019uber} and \wildfire \citep{dataset_wildfire}. A description of the datasets and how they were preprocessed can be found in \Cref{apx:experiments}. The algorithms were run with $k\in\{5,10,15,20\}$, $b\in \{0,0.01n\} \cup \{0.1n,0.2n,\ldots,n\}$ and 30 time steps, where $n$ is the number of points of the time step and $b$ is rounded down to an integer. Not every algorithm was run on all combinations of these parameters. In particular, the optimal solvers were run on a subset of them. The parameters of each experiment are provided in \Cref{apx:experiments}.

\subsection{Results}
\begin{figure}[tb]
\centering
\includegraphics[width=\textwidth]{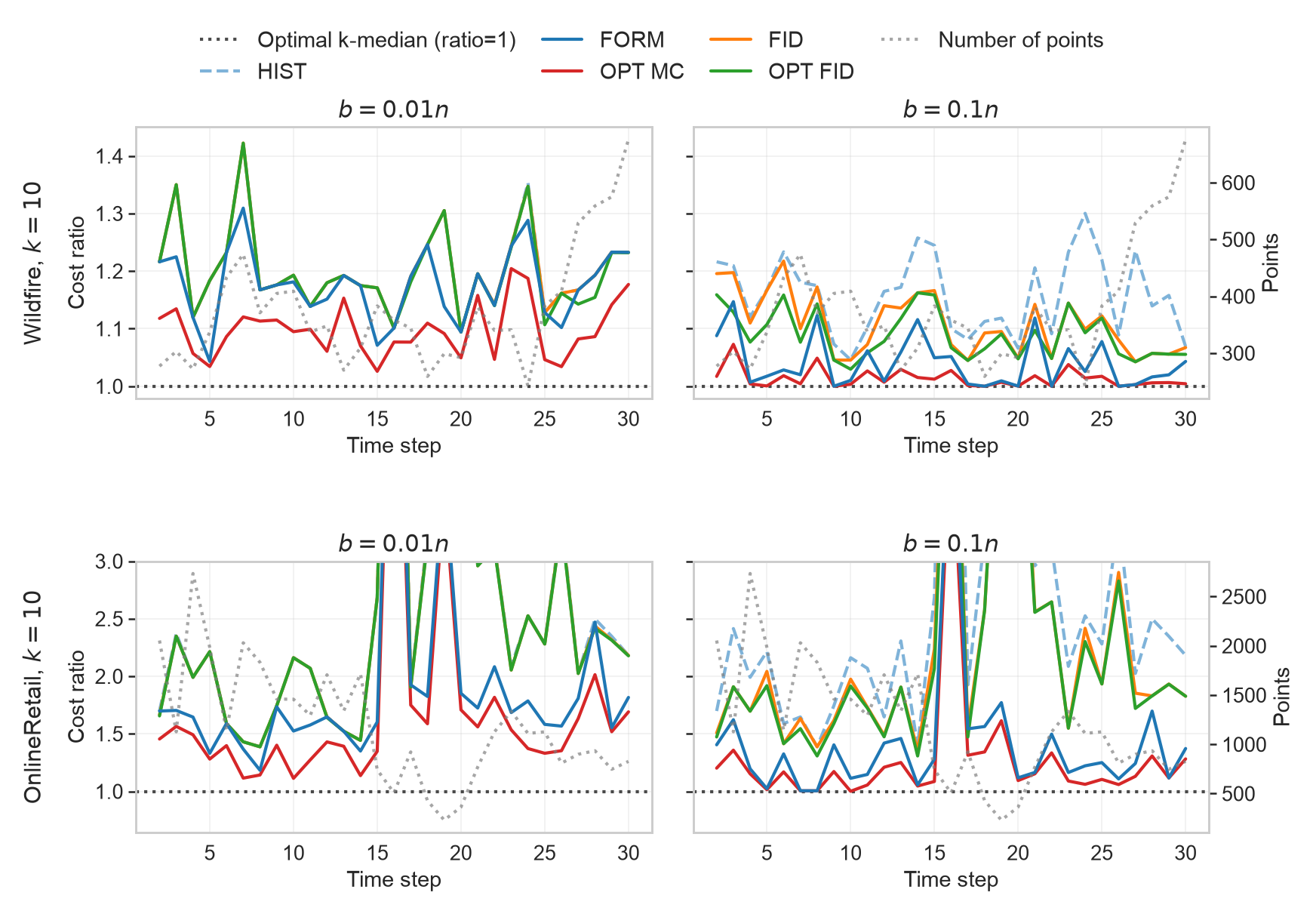}
\caption{Cost over time relative to the optimal $k$-median of each instance, on \wildfire and \onlineretail with $k = 10$ (shared instances, optimal \baseline). The y-axis is cut at $1.45$ and $3$, respectively. For $b = 0.01n$, \fid and \OPTFID largely coincide with HIST.}
\label{fig:effect-of-f}
\end{figure}

We address four questions: whether spending the budget pays off, what the mapping $\map$ contributes, how close \polyalgname comes to the optimum, and how fast it is. Each question is answered in the setting that isolates it, as explained above. \Cref{tab:results} summarizes the results per budget~$b$, and \Cref{fig:effect-of-f} shows the costs over time for a subset of the runs. The results remain consistent with our observations on all datasets and parameters with the optimal \baseline. Plots showing the results for all remaining runs are deferred to Appendix~\ref{apx:experiments}.

% Generated by plots/scripts/results_table.py; requires booktabs.
\begin{table*}[t]
\centering
\footnotesize
\setlength{\tabcolsep}{2pt}
\begin{tabular}{lr@{\,}lr@{\,}lr@{\,}lr@{\,}lr@{\,}l}
\toprule
 & \multicolumn{2}{c}{$b = 0$} & \multicolumn{2}{c}{$b = 0.01n$} & \multicolumn{2}{c}{$b = 0.1n$} & \multicolumn{2}{c}{$b = 0.5n$} & \multicolumn{2}{c}{$b = n$} \\
\midrule
\multicolumn{11}{l}{\emph{The budget pays off} (separate instances, optimal \baseline)} \\
\quad \polyalgname cheaper than HIST & 48.3 & (51.4) & 59.8 & (60.7) & 97.1 & (95.7) & 100.0 & (100.0) & 100.0 & (100.0) \\
\quad \fid cheaper than HIST & 0.0 & (0.0) & 21.8 & (10.0) & 79.7 & (71.3) & 98.6 & (98.9) & 100.0 & (100.0) \\
\midrule
\multicolumn{11}{l}{\emph{The effect of $\map$} (shared instances, optimal \baseline)} \\
\quad Cost of \polyalgname & 1.43 & (1.41) & 1.35 & (1.30) & 1.12 & (1.12) & 1.00 & (1.00) & 1.00 & (1.00) \\
\quad Cost of \fid & 1.70 & (1.69) & 1.62 & (1.48) & 1.47 & (1.49) & 1.16 & (1.17) & 1.00 & (1.00) \\
\quad Cost of \OPTFID & 1.69 & & 1.48 & & 1.46 & & 1.11 & & 1.00 & \\
\quad \polyalgname cheaper than \fid & 48.8 & (50.6) & 57.7 & (56.6) & 94.7 & (94.5) & 100.0 & (100.0) & 0.0 & (0.0) \\
\quad \fid cheaper than \polyalgname & 0.0 & (0.0) & 6.2 & (5.2) & 4.3 & (3.7) & 0.0 & (0.0) & 0.0 & (0.0) \\
\midrule
\multicolumn{11}{l}{\emph{Distance to the optimum} (shared instances, \kmedianpp \baseline)} \\
\quad \polyalgname/\OPTMC, median & 1.073 & & 1.072 & & 1.094 & & 1.066 & & 1.055 & \\
\quad \polyalgname/\OPTMC, max. & 1.518 & & 1.493 & & 1.574 & & 1.602 & & 1.602 & \\
\quad Cost of \polyalgname & 1.52 & (1.48) & 1.44 & (1.35) & 1.22 & (1.20) & 1.09 & (1.08) & 1.09 & (1.07) \\
\quad Cost of \baseline & 1.11 & (1.09) & 1.10 & (1.08) & 1.11 & (1.09) & 1.10 & (1.09) & 1.10 & (1.08) \\
\quad Cost of \OPTMC & 1.35 & & 1.23 & & 1.08 & & 1.00 & & 1.00 & \\
\midrule
\multicolumn{11}{l}{\emph{Running time} (shared instances, \kmedianpp \baseline)} \\
\quad \OPTMC/\polyalgname, median & $1.3 \cdot 10^{3}$ & & $1.2 \cdot 10^{4}$ & & $1.4 \cdot 10^{4}$ & & $1.5 \cdot 10^{4}$ & & $6.6 \cdot 10^{3}$ & \\
\bottomrule
\end{tabular}
\caption{Results per budget $b$. Each block uses the setting that answers its question. Costs are averaged over the time steps and given relative to the optimal $k$-median of the instance; shares are given in percent of the time steps. Where two values are given, the first is computed over all runs of \polyalgname and \fid, and the second, in parentheses, over the runs with exact solutions only; rows with \OPTMC or \OPTFID use the runs with exact solutions. Time step~1 is excluded.}
\label{tab:results}
\end{table*}

\spara{The budget pays off.} To show that the budget has a considerable effect, we use separate instances, and the optimal \baseline. Both \polyalgname and \fid substantially improve on HIST, confirming that some adaptation is necessary as data evolves. For $b > 0$, \polyalgname is cheaper than HIST in $96.9\%$ and \fid in $91.1\%$ of the time steps, with a median cost reduction of $11.5\%$ and $7.4\%$, respectively. Already for $b = 0.1n$, \polyalgname improves on HIST in $97.1\%$ of the time steps, compared to $79.7\%$ for \fid, and from $b = 0.2n$ on in every time step.

\spara{The effect of $\map$.} To isolate the mapping $\map$, \polyalgname and \fid must solve the same instance, start from the same HIST and get the same input clustering \lbeta. We therefore use shared instances and the optimal \baseline. Then the only difference between \polyalgname and \fid is $\map$, and \OPTFID is the exact solution of the same instance without $\map$. The mapping makes \polyalgname effective already with small budgets. Even for $b = 0$, \polyalgname improves on HIST in $48.8\%$ of the time steps, whereas \fid cannot change the historical clustering at all. For $b < n$, \polyalgname is cheaper than \fid in $90.8\%$ of the time steps and more expensive in only $0.9\%$. \Cref{fig:effect-of-f} shows this for \wildfire and \onlineretail.
For $b = 0.01n$, \fid and \OPTFID hardly differ from HIST, whereas \polyalgname already improves on it, most clearly on \onlineretail. For $b = 0.1n$, \polyalgname stays close to \OPTMC, whereas \fid and \OPTFID stay close to HIST. On the runs with exact solutions and $b = 0.1n$, \polyalgname costs on average $1.12$ times the optimal $k$-median, compared to $1.49$ for \fid and $1.46$ for \OPTFID.
Thus, with the mapping $\map$, \polyalgname outperforms the exact solution of the problem without it.

\spara{Distance to the optimum.} Next, we compare \polyalgname with the optimal solution \OPTMC of the same instance. Since the gap between them is relevant for the practical use of \polyalgname, we use shared instances and the \kmedianpp \baseline. The ratio of the costs of \polyalgname and \OPTMC has a median of $1.069$. It is at most $1.10$ in $63.4\%$ and at most $1.20$ in $92.0\%$ of the time steps, and it is at most $1.61$. Hence, \polyalgname performs considerably better than its approximation guarantee of $4+\varepsilon$. The remaining gap is inherited from the \baseline, since \polyalgname moves towards the \kmedianpp clustering, which itself costs on average $1.09$ times the optimal $k$-median on the runs with exact solutions, whereas \OPTMC is not bound to it. This is most visible for large budgets. For $b = n$, \OPTMC reaches the optimal $k$-median, whereas \polyalgname stays at the level of the \baseline (on average $1.07$ times the optimal $k$-median for \polyalgname and $1.08$ for the \baseline). \polyalgname is slightly cheaper, since it keeps HIST whenever HIST is cheaper. Indeed, with the optimal \baseline, the median ratio drops to $1.000$.

\spara{Running time.} To measure the running time of \polyalgname, we use shared instances and the \kmedianpp \baseline. \polyalgname needs at most $23$\,ms per time step (median $1.2$\,ms, at most $2744$ points), and the \kmedianpp \baseline at most $82$\,ms (median $5.9$\,ms). \OPTMC is slower by a median factor of $6.9 \cdot 10^3$ per time step, and by at least a factor of $130$ in every time step. The data supports the theoretical running time of $\bigO(nb + kn\log n)$ (compare Appendix~\ref{apx:runtime}).

\spara{Summary.} The experiments highlight the benefits of our flexible consistency model, and demonstrate that \polyalgname accommodates shifting data well. This enables \polyalgname to perform on par with the unconstrained optimum already with a small budget, while maintaining a tight consistency constraint. With the optimal \baseline, it is on average within $1\%$ of the optimal $k$-median from $b = 0.3n$ on.

\section{Conclusion}
We introduce the \generalproblem problem, generalizing the recent notions of label consistency, by allowing centers to shift or merge through a map $f$. We provide algorithms with theoretical guarantees and show their efficiency through comprehensive experiments. Several directions for future work remain open. Since $f$ naturally handles cluster drifting and merging, natural extensions include allowing splitting as well, or conversely restricting $f$ to a bijection to prevent merging.
Going through a $\beta$-approximate solution yields an overhead in our approach; exploring other methods, such as ILP rounding, is another promising direction.
Finally, it would be intriguing to extend our approach to yield a polynomial-time algorithm for the original \LCD problem.

\section*{Acknowledgments}
This research was supported by project ExCLUS (2024-05603) and the Centre for AI Reasoning in Mathematics and Software (2026-02116) funded by the Swedish Research Council, the Marie Curie Doctoral Training Network ARMADA (101168951) and the Wallenberg AI, Autonomous Systems and Software Program (WASP) funded by the Knut and Alice Wallenberg Foundation. Some of the computations were enabled by the supercomputing resource Berzelius provided by National Supercomputer Centre at Linköping University and the Knut and Alice Wallenberg Foundation.
An LLM tool was used for light editing tasks such as grammar checking, typo correction, and other minor polishing. Furthermore, generative AI was used to help implement our methods, analyze the experimental results and support the literature review. Neither an LLM nor any other kind of generative AI was used for the development of our research ideas and their analysis.

\clearpage

\bibliography{main}

\newpage

\appendix

\section{Pseudocode}
\subsection{\fptalgnameslong}
\label{sec:pseudocodeFPT}
\begin{algorithm}[H]
\caption{\fptalgnameslong (\fptalgname)}
\begin{algorithmic}[1]
\Require An instance $\consinst$ of \LCCMMed, a $\beta$-approximate solution~$\lbeta$ for unconstrained $k$-median on $(\CX,\distance)$
\Ensure $(\lc,\nearestmap)$ a $(\beta+2)$-approximate solution in $\FPT(k)$ time
\State  Guess $f$%
, such that $\nearestmap= \pi \circ \mapopt$,
\Statex \hspace{\algorithmicindent} where $\pi(c^*) = \argmin_{c \in \betaC} \distance(c, c^*)$ for all $c^* \in \optC$
\Statex
\Comment{Note that such $\nearestmap$ exists, by existence of $\pi$ and $\mapopt$}
\State $S \gets$ the $n-b$ points with the smallest  $ \regret_\lbeta(x,\nearestmap(\lh(x)))$ values
\State $\lc(x) \gets
\begin{cases}
    \map(\lh(x)), & \text{if } x \in S \\
    \argmin_{c \in \betaC} \distance(x, c), & \text{if } x \notin S
\end{cases}$
\State \textbf{return} $(\lc, \nearestmap)$
\label{algo:betaplus2FPT:ret}
\end{algorithmic}
\end{algorithm}

\subsection{\textsc{FindBestSolution}}
\label{sec:pseudoFindBestSolution}

\begin{algorithm}[H]
\caption{\textsc{FindBestSolution}}\label{alg:bestsol}
\begin{algorithmic}[1]
\Require An instance $\CI = \consinst$ of \LCCMMed, and a center set $T$
\Ensure $(\lc, \hat{\map})$ best cost for $\CI$ with $k$ centers from $T$
\State $\text{Cost}\gets\infty, \text{Sol}\gets \emptyset$, $ f\gets \textbf{id}$
\For{every $k$-multiset $S$ of $T$}
    \For{every mapping $\sigma: S \to S$}
        \State Define $\hat{f}: \lh \to S$ as $f(\lh_i) = \sigma(s_i), i \in [k]$
        \State $\text{newCost} \gets \infty, \text{newSol}\gets \emptyset$
        \State $(\text{newCost}, \text{newSol}) \gets$ \textsc{FindOptAsgn}$(\CI,(S,\hat{f}))$  \Statex \Comment{use~\Cref{lem:optasgn}}
        \If{$\text{newCost}< \text{Cost}$}
            \State Cost $\gets$ newCost
            \State Sol $\gets$ newSol
            \State $f\gets \hat f$
        \EndIf
    \EndFor
\EndFor
\State \Return (Sol, ${f})$
\end{algorithmic}
\end{algorithm}

\section{Omitted proofs}
\label{apx:omittedproofs}

\subsection{Proof of \texorpdfstring{\Cref{cor:4epsapprox}}{Corollary 1}}
\label{sec:proof4eps}
\begin{proof}
The result follows immediately by substituting the randomized $(2+\varepsilon)$-approximation for unconstrained $k$-median of~\citet{cohen20252+}, which succeeds with high probability, as the baseline $\lbeta$ in \Cref{thm:betaplustwopolytime}.
\end{proof}

\subsection{Proof of \texorpdfstring{\Cref{cor:5epsapprox}}{Corollary 2}}
\label{sec:proof5eps}
\begin{proof}
Similarly, the result follows by substituting the deterministic local search $(3+\varepsilon)$-approximation for unconstrained $k$-median by~\citet{DBLP:journals/siamcomp/AryaGKMMP04} as the baseline $\lbeta$ in \Cref{thm:betaplustwopolytime}.
\end{proof}

\subsection{Proof of \texorpdfstring{\Cref{lem:optimalityhatfS}}{Lemma 1}}
\label{sec:proofhatfS}

\begin{lemma}
\label{lemma:knapsack}
Given $s^*$, the solution of Minimum-Cost \mckp over the constructed instance by \polyalgname, we can compute $\mathbf{m}=\allowbreak (m_1,\allowbreak \ldots\allowbreak ,m_k)$, where $m_i=s^*(i)$. Then,
\[
\mathbf{m}\in\argmin_{\substack{m_1,\ldots,m_k\\\sum_i m_i \geq n-b}} \sum_{i=1}^k \bestcost_{\lbeta,i}(m_i).
\]
\end{lemma}

\begin{proof}[Proof of \Cref{lemma:knapsack}]
We set $\mathbf{m}=(m_1,\ldots, m_k) = (s^*(1),\ldots, s^*(k))$. Since $w_{ij}=|H_i|-j$ and $c_{ij}=\bestcost_{\lbeta,i}(j)$, a choice $s$ of one item per class satisfies the capacity constraint $\sum_{i=1}^k w_{i,s(i)}\leq b$ if and only if $\sum_{i=1}^k s(i)\geq n-b$, and its cost is $\sum_{i=1}^k \bestcost_{\lbeta,i}(s(i))$. Hence, the feasible solutions of the \mckp instance correspond one-to-one to the vectors $(m_1,\ldots,m_k)$ with $m_i\in\{0,\ldots,|H_i|\}$ and $\sum_{i=1}^k m_i\geq n-b$, and corresponding solutions have the same objective value. Since $s^*$ is optimal, it follows that
\[
\mathbf{m} \in \argmin_{\substack{m_1,\ldots,m_k\\\sum_i m_i \geq n-b}} \sum_{i=1}^k \bestcost_{\lbeta,i}(m_i). \qedhere
\]
\end{proof}

\begin{proof}[Proof of \Cref{lem:optimalityhatfS}]
Since $\regret_\lbeta(x,c)\geq 0$ for $c\in\betaC$, removing points from $S$ does not increase the regret, so we may assume $|S| = n-b$. Let $(f, S)$ be any valid mapping and subset such that $|S| = n - b$ and let $m_i' = |S \cap H_i|$ denote the number of points preserved in cluster $H_i$. By partitioning the objective function across the $k$ historical clusters, and applying \Cref{lemma:knapsack}, we obtain
\begin{align*}
\sum_{x \in S} \regret_{\lbeta}(x, f(\lh(x))) &= \sum_{i=1}^k \sum_{x \in S \cap H_i} \regret_{\lbeta}(x, f(h_i))
 \ge \sum_{i=1}^k \zeta_{\lbeta,i}(f(h_i), m_i')  \\
&\ge \sum_{i=1}^k \bestcost_{\lbeta,i}(m_i')
 \ge \sum_{i=1}^k \bestcost_{\lbeta,i}(m_i)  \\
&= \sum_{x \in \hat{S}} \regret_{\lbeta}(x, \hat{\map}(\lh(x))). \qedhere
\end{align*}

\end{proof}

\subsection{Proof of \texorpdfstring{\Cref{thm:generalClustering}}{Theorem 4}}
\label{apx:proofgeneralcluster}

\begin{lemma}[Triangle inequality for powers]
\label{lem:triangleIneq}
Fix some  $z \in \reals_{\ge 1}$, and $(\CX,\distance)$ a metric space. Then for any $a,b,c\in \CX$, and for any $\varepsilon>0$:
$\distance(a,b)^z\leq (1+\varepsilon)^{z-1}\distance(a,c)^z+\left(\frac{1+\varepsilon}{\varepsilon}\right)^{z-1}\distance(b,c)^z$.
\end{lemma}
\begin{proof}
Let $u=\distance(a,c)$ and $v=\distance(b,c)$, so that $\distance(a,b)\leq u+v$ by the triangle inequality. Since $t\mapsto t^z$ is convex for $z\geq 1$, for every $\lambda\in(0,1)$ we have
\[
(u+v)^z = \left(\lambda\cdot\frac{u}{\lambda} + (1-\lambda)\cdot\frac{v}{1-\lambda}\right)^z \leq \lambda^{1-z}u^z + (1-\lambda)^{1-z}v^z.
\]
Setting $\lambda = 1/(1+\varepsilon)$ gives $\lambda^{1-z}=(1+\varepsilon)^{z-1}$ and $(1-\lambda)^{1-z}=\left(\frac{1+\varepsilon}{\varepsilon}\right)^{z-1}$, which proves the claim.
\end{proof}

\begin{proof}
Given an instance $\CI=\consinst$, we denote by $\opt_z$ the minimum achievable cost on $\CI$ under the $\cost_z(\cdot)$ objective.
To show \Cref{thm:generalClustering}, we adapt \Cref{alg:polytimeapprox} by extending the definition of regret $\regret^z_\lc(x,c) = \distance(x,c)^z - \distance(x,\closestx_\lc)^z$ (with $\delta_\lc(x,c)=\regret^1_\lc(x,c)$). Consider the generalized-\polyalgname algorithm, identical to \Cref{alg:polytimeapprox}, except that the regret $\regret$ is replaced by $\regret^z$. We will use generalized-\polyalgname to show \Cref{thm:generalClustering}. To do so, we adapt the proofs of  \Cref{thm:FPT2beta,thm:betaplustwopolytime} by using the triangle inequality for powers (\Cref{lem:triangleIneq}). Note that apart from the cost bounding, the remainder of the proof of \Cref{thm:betaplustwopolytime} is identical for generalized-\polyalgname (by switching $\regret$ for $\regret^z$).

Now, we focus on bounding the cost
\begin{align*}
\cost_z(\lc) &= \sum_{x \in S} \distance(x, \map(\lh(x)))^z + \sum_{x \notin S} \distance(x, \closestx_\lbeta)^z\\
 &= \sum_{x \in S} \delta^z_\lbeta(x, \map(\lh(x))) + \sum_{x \in \CX} \distance(x, \closestx_\lbeta)^z\\
 &\le \sum_{x \in S^*} \delta^z_\lbeta(x, \nearestmap(\lh(x))) + \sum_{x \in \CX} \distance(x, \closestx_\lbeta)^z\\
&= \sum_{x \in S^*} \distance(x, \pi(\lopt(x)))^z + \sum_{x \notin S^*} \distance(x, \closestx_\lbeta)^z\\
&\leq \sum_{x \in S^*} \Big( \left(\frac{1+\varepsilon}{\varepsilon}\right)^{z-1} \distance(x,\lopt(x))^z \\
& \qquad + \left(1+\varepsilon\right)^{z-1}\distance(\lopt(x),\pi(\lopt(x)))^z \Big)
+ \sum_{x \notin S^*} \distance(x, \closestx_\lbeta)^z,
\end{align*}
where the first inequality follows as in \Cref{lem:optimalityhatfS}, since its proof only uses $\regret^z_\lbeta\geq 0$, and the last inequality follows from \Cref{lem:triangleIneq} with $\varepsilon>0$. Since $\pi(\lopt(x))$ is a center of $\betaC$ closest to $\lopt(x)$, and $\closestx_{\lbeta}\in\betaC$, we have $\distance(\lopt(x),\pi(\lopt(x)))\leq\distance(\lopt(x),\closestx_{\lbeta})$. By \Cref{lem:triangleIneq} with $\eta>0$, it follows that $\distance(\lopt(x),\pi(\lopt(x)))^z\leq(1+\eta)^{z-1} \distance(\lopt(x),x)^z + \left(\frac{1+\eta}{\eta}\right)^{z-1}\distance(x,\closestx_{\lbeta})^z$ for every $x\in S^*$.
Therefore, we have
\begin{align*}
\cost_z(\lc) &\leq \left( \left(\frac{1+\varepsilon}{\varepsilon}\right)^{z-1} + ((1+\varepsilon)(1+\eta))^{z-1} \right) \opt_z \\
&+  \sum_{x \in S^*}\left(\frac{(1+\varepsilon)(1+\eta)}{\eta}\right)^{z-1}\distance(x,\closestx_{\lbeta})^z + \sum_{x \notin S^*} \distance(x, \closestx_{\lbeta})^z\\
&\leq  \left(\left(\frac{1+\varepsilon}{\varepsilon}\right)^{z-1} + ((1+\varepsilon)(1+\eta))^{z-1}\right) \opt_z \\
&+ \left(\frac{(1+\varepsilon)(1+\eta)}{\eta}\right)^{z-1} \beta\,\opt_z,
\end{align*}
where the first inequality uses $\sum_{x\in S^*}\distance(x,\lopt(x))^z\leq\opt_z$, and the second uses $\left(\frac{(1+\varepsilon)(1+\eta)}{\eta}\right)^{z-1}\geq 1$ and that $\lbeta$ is a $\beta$-approximate solution for unconstrained $(k,z)$-clustering, whose optimal cost is at most~$\opt_z$.
Setting $\eta = 2$ and $\varepsilon = 0.3$, we
get
\[
\cost_z(\lc) \leq \left( 4.34^{z-1} + 3.9^{z-1} + 1.95^{z-1}\beta \right) \opt_z. \qedhere
\]
\end{proof}

\subsection{Proof of~\texorpdfstring{\Cref{lem:coreize}}{Lemma 2}}
\begin{proof}
This follows by an averaging argument. Any point in  $\core(\pi^*_i)$ contributes at least $0$ to $\cost(\pi^*_i)$, whereas any point not in $\core(\pi^*_i)$ contributes at least $(1+\varepsilon/2)\frac{\cost(\pi^*_i)}{|\pi^*_i|}$ to $\cost(\pi^*_i)$. Therefore, the number of points not in $\core(\pi^*_i)$ is at most $\frac{|\pi^*_i|}{1+\varepsilon/2}$, implying the desired bound.
\end{proof}

\subsection{Proof of~\texorpdfstring{\Cref{lem:optasgn}}{Lemma 4}}
\begin{proof}
    The idea is to show that assignment with minimum \emph{regret} is optimal, for some suitable notion of regret. More formally, let $\vec{r}_x= d(x,T)-d(x,f(\lh(x)))$. The algorithm first computes $\vec{r}_x$ for every $x \in \CX$, and then computes a set $R \subseteq \CX$ of size at most $b$ that corresponds to the  $b$ points with minimum values in $\vec{r}$ that are negative.
    Next, the algorithm  assigns every point $x \in \CX$ to $f(\lh(x))$ (i.e., it keeps all labels under $f$), and then,
    simply reassigns every point in $R$ to a closest center in $T$.
    It is clear that this algorithm runs in polynomial time in $|\CI|$ and re\-labels at most $b$ points under $f$. Towards proving its correct\-ness, let $\opt(\CI,(T,f))$ denote the cost of optimal assignment to $T$ under $f$, and let $A(\CI,(T,f))$ be the cost of the assignment obtained from the above described algorithm.
    Furthermore, let $\Gamma=\sum_{x \in \CX} d(x, f(\lh(x)))$, denote the cost of assigning every point $x\in\CX$ to $f(\lh(x))$.
    Then, note that $A(\CI,(T,f)) = \sum_{x \in R} (d(x,T)-d(x,f(\lh(x)))) + \Gamma$.
    Let~$R^* \subseteq \CX$ be the set of points relabeled by the optimal solution under~$f$.
 Then, we have
    \begin{align*}
        &\opt(\CI,(T,f)) = \sum_{x \in R^*} d(x,T) + \sum_{x \notin R^*} d(x,f(\lh(x)))\\
        &= \sum_{x \in R^*} (d(x,T)-d(x,f(\lh(x)))) + \sum_{x \in R^*} d(x,f(\lh(x))) + \\ &\sum_{x \notin R^*} d(x,f(\lh(x)))\\
        &\geq \sum_{x \in R} (d(x,T)-d(x,f(\lh(x))))  + \Gamma = A(\CI,(T,f)). \qedhere
    \end{align*}
\end{proof}

\subsection{Proof of~\texorpdfstring{\Cref{lem:sizeoft}}{Lemma 5}}
\begin{proof}
We bound the size of $T_j$ constructed by the algorithm in iteration $j$.
\begin{claim}
For every $j \in \{1,\dots, N\}$, with probability at least $1-\frac{\delta}{2Nk}$, it holds that $|T_j| \le {24\rho k }/{\varepsilon^2}+k$.
\end{claim}
\begin{proof}
Fix an iteration $j \in \{1,\dots, N\}$, and let $t_j =\frac{\varepsilon\lambda}{k\ell_j}$, the threshold used by the algorithm to construct $T_j$ in iteration $j$. We say a point $x \in \CX$ is a \emph{nearby} point if  $d(x,O^*)\le t_j/2$. Similarly, we say $x \in \CX$ a \emph{faraway} point if $d(x,O^*) >t_j/2$.

    First, it is easy to see that the number of nearby points in $T_j$ is at most $k$ since, for every optimal center $o^*_i \in O^*$, there can be at most one point in $T_j$. Next, we bound the number of faraway points in terms of $\ell_j$.

    \begin{proposition}\label{prop:farpts}
The number of faraway points in $T_j$ is at most $20k\ell_j/\varepsilon + k\ell_j$.
    \end{proposition}
    \begin{proof}
        Call a cluster in $\Pi^*$ \emph{small} if it contains at most $\ell_j$ points, otherwise call it \emph{large}. Therefore, the number of faraway points from small clusters is at most $k\ell_j$.
Now, for a large cluster, any of its point that is faraway contributes at least $t_j/2$ to the optimal cost. Hence, the number of faraway points from large clusters is at most $\frac{\opt}{t_j/2} \le \frac{2\opt k \ell_j}{\varepsilon\lambda} \le 20 k \ell_j/\varepsilon$, since $\lambda \geq \opt/10$. The bound follows by adding faraway points from small and large clusters.
    \end{proof}

The algorithm picks every faraway point with probability at most $\min\{1,\frac{\rho}{\varepsilon\ell_j}\}$. Now, if $\frac{\rho}{\varepsilon\ell_j}>1$, then $\ell_j < \rho/\varepsilon$. Hence,
$|T_j| \le k + 20k\ell_j/\varepsilon + k\ell_j \le k + 21k\rho/\varepsilon^2$.

   Now, consider the case when $\frac{\rho}{\varepsilon \ell_j} \le 1$. We will bound the number of faraway points picked by the algorithm to construct $T_j$, since the number of nearby points in $T_j$ is bounded by $k$, as mentioned above. Let \far be the set of faraway points.
Since the algorithm picks a point from \far with probability at most $\frac{\rho}{\varepsilon\ell_j}$, we have that expected number of faraway points in $T_j$ is at most $\frac{\rho}{\varepsilon\ell_j} |\far| \le \frac{20.5\rho k}{\varepsilon^2}$, since $|\far|\le \frac{20k\ell_j}{\varepsilon}+k\ell_j$ from Proposition~\ref{prop:farpts}, and $0<\varepsilon\leq 1/2$.
Hence, using Chernoff bounds with $\mu_0=21\rho k/\varepsilon^2$ as an upper bound on the expectation, we have   \[
\Pr[|T_j \cap \far|> 24\rho k/\varepsilon^2] \le e^{\frac{-1}{49} \frac{21\rho k}{3\varepsilon^2}} \le e^{- \rho k/(7\varepsilon^2)} \le \delta/(2Nk),
   \]
   since $\varepsilon\le 1/2$.

Therefore, with probability at least $1-\delta/(2Nk)$, it holds that $|T_j| \le 24\rho k/\varepsilon^2 + k$.
\end{proof}

Using the above claim, we have that, with probability at least $1-\delta/2$, it holds that for all $j \in \{1,\dots, N\}$, $|T_j|\le {25\rho k }/{\varepsilon^2}$. The lemma follows since $|T| \leq \sum_{j} |T_j| \leq 25\rho k N/\varepsilon^2$.
\end{proof}

\subsection{Proof of~\texorpdfstring{\Cref{lem:leadersetint}}{Lemma 6}}
\begin{proof}
Fix an optimal cluster $\pi^*_i \in \Pi^*$ and corresponding iteration $\hat{j} \in \{1,\dots, N\}$ such that $\ell_{\hat{j}}/(1+\varepsilon) \le |\pi^*_i| \le \ell_{\hat{j}}$. We claim that $\Pr[T_{\hat{j}} \text{ contains a point from } \ecore(\pi^*_i)] \ge 1- \delta/(2Nk)$, which implies the lemma by union bound over all optimal clusters.

Towards proving the claim, we say that $T_{\hat{j}}$ constructed by the algorithm is \emph{bad} for $\pi^*_i$ if $T_{\hat{j}}$ does not contain any point from $\ecore(\pi^*_i)$.
Let $\mathcal{E}$ be the event that $T_{\hat{j}}$ constructed by the algorithm is bad for $\pi^*_i$. In case $\mathcal{E}$ happens, then we have that for every point $x \in \core(\pi^*_i)$, it holds that $d(x,T_{\hat{j}}) > \frac{\varepsilon \opt}{2k |\pi^*_i|} \ge \frac{\varepsilon\lambda}{k\ell_{\hat{j}}}$. Thus, every point $x\in \core(\pi^*_i)$ was considered as a candidate for adding to $T_{\hat{j}}$ in the iteration $\hat{j}$. Therefore,
\begin{align*}
    \Pr[T_{\hat{j}} \text{ is bad for } \pi^*_i] &\le \prod_{x \in \core(\pi^*_i)} (1-\frac{\rho}{\varepsilon \ell_{\hat{j}}}) \le e^{-\frac{\rho}{\varepsilon \ell_{\hat{j}}} \frac{\varepsilon}{2+\varepsilon}|\pi^*_i|}\\
    &\leq e^{-\frac{\rho}{(1+\varepsilon)(2+\varepsilon)}} \le \frac{\delta}{2Nk}. \qedhere
\end{align*}
\end{proof}

\subsection{Proof of \texorpdfstring{\Cref{thm:fid2FPT}}{Theorem 6}}
\label{apx:prooffid}
\begin{proof}
    The algorithm is essentially the same as~\Cref{alg:fptapx}, except that it guesses the historical centers retained by the optimal solution and then finds leaders only for the other optimal centers. Towards this, we modify Line~\ref{alg:line:findbestsol} of~\Cref{alg:fptapx} to instead invoke $\textsc{FindBestSolutionLC}(\CI,T)$, whose pseudocode is shown in~\Cref{alg:bestsollc}, which invokes the following lemma to obtain an optimal assignment to a given candidate center set, if exists.

\begin{lemma}\label{lem:optasgnlc}
    There exists an algorithm that, given an instance $\CI=\consinst$ of \LCD  and a  set $T \subseteq \CX$  of size at most $k$,  runs in polynomial time in $|\CI|$ and
    finds an optimal-cost assignment of points in $\CX$ to $T$ with at most $b$ relabelings if one exists, and otherwise reports that $T$ is infeasible.
\end{lemma}
\begin{proof}
    Let $H$ denote the set of historical centers. Furthermore, let
    $H'\subseteq T$ be the historical centers in $T$, and let $T' = T \setminus H'$. Finally, let $\CX' \subseteq \CX$ be the points assigned to centers in $H\setminus H'$ in $\lh$.
    The algorithm  reports  $T$ is infeasible if $|\CX'| > b$ and halts. Otherwise, the algorithm does the following: for every point $x \in \CX'$, it assigns $x$ to a closest center in $T$, and for every point $x \in \CX\setminus \CX'$, it assigns $x$ to $\lh(x)$ (i.e., it retains the historical assignment). Let $b' = b - |\CX'|$ and let $\lh'$ denote this assignment. If $b'= 0$,  the algorithm returns $\lh'$.
    If $b'>0$, the algorithm follows the idea of the algorithm of~\Cref{lem:optasgn} that uses a regret function to reassign $b'$ points in $\lh'$.
    More formally, let $\vec{r}_x= d(x,T)-d(x,\lh'(x))$. The algorithm  computes $\vec{r}_x$ for every $x \in \CX$, and then computes a set $R \subseteq \CX$ of size at most $b'$ that corresponds to the  $b'$ points with minimum values in $\vec{r}$ that are negative.
    Next, the algorithm
    simply reassigns every point in $R$ to a closest center in $T$. This finishes the construction of the assignment.
    It is clear that this algorithm runs in polynomial time in $|\CI|$ and re\-labels at most $b'+|\CX'|=b$ points.
    For correctness,  if $b'= 0$, then note that $\lh'$ is optimal since $|\CX'|=b$, and the algorithm reassigned every point in $\CX'$ to a closest center in $T$. For the other case when $b' >0$, let $\opt(\CI,T)$ denote the cost of optimal assignment to $T$, and let $A(\CI,T)$ be the cost of $\lc$.
    Furthermore, let $\Gamma=\sum_{x \in \CX} d(x, \lh'(x))$ denote the cost of $\lh'$. Then  note that $A(\CI,T) = \sum_{x \in R} (d(x,T)-d(x,\lh'(x))) + \Gamma$.
    Let~$R^* \subseteq \CX$ be the set of points relabeled by the optimal solution.
 Then, we have
     \begin{align*}
        \opt(\CI,T) = &\sum_{x \in R^*} d(x,T) + \sum_{x \notin R^*} d(x,\lh'(x))\\
        = &\sum_{x \in R^*} (d(x,T)-d(x,\lh'(x))) +\\ &\sum_{x \in R^*} d(x,\lh'(x)) +  \sum_{x \notin R^*} d(x,\lh'(x))\\
        \geq &\sum_{x \in R} (d(x,T)-d(x,\lh'(x)))  + \Gamma = A(\CI,T). \qedhere
    \end{align*}
\end{proof}
    Let $H^*$ be the set of historical centers present in some (fixed) optimal solution with centers $O^*$.
    The correctness follows due to (i) the fact that there is an iteration of the first for loop of~\Cref{alg:bestsollc} that corresponds to the enumeration of $H^*$,  (ii) from~\Cref{lem:sizeoft} and~\Cref{lem:leadersetint}, which imply that $T$ contains a point from  $\ecore$ of every optimal center in $O^*\setminus H^*$,
    and (iii) from~\Cref{lem:optasgnlc} which finds an optimal assignment to a candidate center set for \LCD. Finally, the running time of the algorithm is  $\bigO\left(\left(\frac{k^2\log^2k \cdot \log(k/\varepsilon)}{\varepsilon^3}\right)^k \cdot n\right)$ using analysis  similar to~\Cref{thm:fptapx}.
\end{proof}
\begin{algorithm}[t]
\caption{\textsc{FindBestSolutionLC}}\label{alg:bestsollc}
\begin{algorithmic}[1]
\Require An instance $\CI = \consinst$ of \LCD, and a center set $T$
\Ensure $\lc$ best cost for $\CI$ with $k$ centers from $T$
\State $\text{Cost}\gets\infty, \text{Sol}\gets \emptyset$
\For{every subset $H'\subseteq \histC$}
\For{every multiset $S$ of $T$ of size $k - |H'|$}
    \State $\text{newCost} \gets \infty, \text{newSol}\gets \emptyset$
    \If{\textsc{FindOptAsgn}$(\CI,H' \cup S)$ is feasible} \Comment{use~\Cref{lem:optasgnlc}}
        \State Let (newCost, newSol) be the solution returned by \textsc{FindOptAsgn}$(\CI,H' \cup S)$
        \If{$\text{newCost}< \text{Cost}$}
           \State Cost $\gets$ newCost
            \State Sol $\gets$ newSol
        \EndIf
    \EndIf
  \EndFor
\EndFor
\State \Return Sol
\end{algorithmic}
\end{algorithm}

\section{Results for \texorpdfstring{\LCCMCenter}{MC k-center}}
\label{sec:kcenter}

In this section, we show that we can obtain a $3$-approximation for \LCCMCenter, where $\cost_\infty(\lc)=\max_{x\in \CX} d(x,\lc(x))$.
\begin{theorem}
\label{thm:kcenter}
There is a polynomial-time $3$-approximation algorithm for \LCCMCenter.
\end{theorem}
\begin{proof}
Let  $\CI=\consinst$ be an instance of \LCCMCenter.
Let $(\lopt, \mapopt)$ be an optimal feasible solution to $\CI$ with optimal radius $r^* = \cost_\infty(\lopt)$, and let $S^* = \{x \in \CX : \lopt(x) = \mapopt(\lh(x))\}$ be the set of points whose labels are preserved by $(\lopt, \mapopt)$.

We note that since $r^*$ is necessarily equal to one of the pairwise distances in $(\CX,d)$, we can guess $r^*$ by trying all $\bigO(n^2)$ pairwise distances~\citep{hochbaum1985best}. Given $r^*$, we consider the following algorithm:
(i) Compute $\sigma$, a $2$-approximate solution for unconstrained $k$-center over $(\CX,d)$ (e.g., using the greedy algorithm from \citet{hochbaum1985best}). (ii) Assign each historical cluster center $h_i\in \histC$ to the center $c\in \betaC$ which preserves the most of its assigned points within radius $3r^*$, i.e.,
     $f(h_i) \coloneqq \argmax_{c\in \betaC}|\{x\in H_i \mid d(x,c)\leq 3r^*\}|.$
Now, we simply assign points to the new corresponding center, if it is close enough, or to the closest center in $\betaC$, i.e.,
\begin{equation*}
    \lc(x) \coloneqq
    \begin{cases}
        f(\lh(x)) & \text{if } d\left(f(\lh(x)),x\right) \leq 3r^*\\
        \argmin_{c\in \betaC} d(c,x) & \text{otherwise}
     \end{cases}
\end{equation*}
By construction, $(\lc,\map)$ is a $3$-approximation for \LCCMCenter, and $|\algC|\leq|\betaC|\leq k$.

Now, we show that $(\lc,\map)$ satisfies the budget constraint $\Delta_\map(\lh,\lc)\leq b$.
Since $\lbeta$ is a $2$-approximation, every optimal center $\mapopt(h_i) \in \optC$ is within distance $2r^*$ of at least one center $c' \in \betaC$.

For any point $x\in S^*\cap H_i$, we have $d(x,\mapopt(h_i))\leq r^*$.
Hence, $d(x,c')\leq d(x,\mapopt(h_i)) + d(\mapopt(h_i),c') \leq 3r^*$. Therefore, $S^*\cap H_i \subseteq \{x\in H_i \mid d(x,c')\leq 3r^*\}$. Since $f$ is chosen to maximize the size of this set of preserved points, we have that
$|\{x\in H_i \mid d(x,\map(h_i)) \leq 3r^*\}|\geq |\{x\in H_i \mid d(x,c')\leq 3r^*\}|\geq |S^*\cap H_i|$.

By summing over all historical clusters, we get that the algorithm preserves at least $\sum_{i=1}^k|S^*\cap H_i| = |S^*|\geq n-b$ points, and therefore it reassigns at most $\Delta_\map(\lh,\lc)\leq \Delta_{\mapopt}(\lh,\lopt)\leq b$ points.
\end{proof}

\section{Additional experimental results}
\label{apx:experiments}

\subsection{Description of datasets}
For every dataset, a time step groups all records of a fixed time interval together. For the experiments, we use the first 30 time steps.

The \wildfire dataset \citep{dataset_wildfire} contains data of 1.88 million wildfires in the United States for the period from 1992 to 2015. A time step represents a day and groups all fires during that day. We use the location data as features and let the dataset start on 01.06.2006.

The \onlineretail dataset \citep{online_retail_352} consists of around 542,000 transactions of online retail in the period from 01.12.2010 to 09.12.2011. A time step represents a day and groups all transactions during that day. We use the three numerical features Quantity, UnitPrice and CustomerID, and drop the transactions without a CustomerID (about 25\%).

The \power dataset \citep{individual_household_electric_power_consumption_235} contains about 2 million electric power measurements taken in a house located in Sceaux (France) between 16.12.2006 and 26.11.2010. A time step represents a day and groups all measurements during that day. We use the seven features that are not time related and drop the measurements with missing values.

The \twitter dataset \citep{twitter_geospatial_data_1050} contains about 14 million geotagged tweets from the United States in the period from 12.01.2013 to 18.01.2013. A time step represents a minute and groups all tweets during that minute. We use the location data as features.

The \uber dataset \citep{fivethirtyeight2019uber} contains about 4.5 million Uber pickups in New York City in the period of April to September 2014, and 14.3 million pickups from January to June 2015. We use the 564,000 pickups of April 2014. A time step represents an hour and groups all pickups during that hour. We use the location data as features and let the dataset start with the first hour of 01.04.2014.

For \wildfire and \uber, we convert longitude and latitude into kilometers, using the length of one degree at a typical latitude of the dataset ($39.5^\circ$N for \wildfire, the latitude of New York City for \uber). Since each of these datasets covers a bounded region, the Euclidean distance between these coordinates approximates the distance on the globe well. For \twitter, we use longitude and latitude directly.

\subsection{Implementation of Baseline and FID}
\spara{Baseline.} The \kmedianpp variant of \baseline first runs \kmedianpp, which starts with a random center and then iteratively samples the next center with probability proportional to its distance to the nearest existing center. This is done until $k$ centers are sampled. As a post-processing step, it applies one iteration of Lloyd's refinement \citep{lloyed_1982_Squares}, which replaces the center of each cluster by the cluster's medoid. The optimal variant of \baseline solves the $k$-median problem exactly, as described below.

\spara{\fid.} Given a historical solution, \fid tries to replace the $l$ smallest clusters with new clusters, where $l$ runs from $0$ to $k$, while adhering to the budget. Its pseudocode is given as \Cref{alg:fid}. Note that its running time is $\bigO(nk^4)$ and therefore also polynomial.

\begin{algorithm}
\caption{\fid}\label{alg:fid}
\begin{algorithmic}[1]
\Require An instance $\CI = \consinst$ of \LCCMMed, an unconstrained $k$-median solution~$\lbeta$ on $(\CX,\distance)$
\Ensure A feasible solution $(\lc,\text{id})$
\State Sort the clusters of $\psi$ in increasing order of size.
\For{$l$ from $0$ to $k$}
    \If{the first $l$ clusters together contain more than $b$ points}
        \State Break
    \EndIf
    \State $C' \gets$ centers of clusters $l+1,\ldots,k$
    \For{$i$ from $1$ to $l$} \Comment{Assign new centers greedily}
        \State $c\gets$ center in $\betaC$ that minimizes the $k$-median cost of $\CX$ assigned to $C'\cup\{c\}$.
        \State $C'\gets C'\cup\{c\}$
    \EndFor
    \State Reassign all points in the first $l$ original clusters to their nearest center in $C'$
    \State $\phi_l\gets$ resulting assignment with centers $\algC = C'$
    \State While there is still budget, reassign the remaining points $x$ to their closest center in $C_{\phi_l}$, in decreasing order of the regret $\regret_{\phi_l}(x,c_x)$ of their current center $c_x$.
\EndFor
\State \Return $\phi_l$ or $\psi$ with the lowest cost
\end{algorithmic}
\end{algorithm}

\subsection{Optimal algorithms}
The optimal algorithms were implemented as ILP solvers. \OPTMC solves \LCCMMed (\Cref{def:generalproblem} with $z = 1$), \OPTFID solves \LCD (\Cref{def:labconsid} with $z = 1$), and the optimal $k$-median solves $k$-median (the special case $b = n$). In the following, we give the ILP formulations used. All three select the centers among the points of the instance $\CX = \{x_1, \ldots, x_n\}$. Let $d_{ij} \coloneqq \distance(x_i, x_j)$ and $(a)^+ \coloneqq \max\{a, 0\}$. We first give the ILP formulation of the optimal $k$-median and then extend it by the budget and, for \OPTMC, by the mapping~$\map$. For each point $x_j$, a binary variable $y_j$ indicates whether $x_j$ is a center, and for each point $x_i$, a continuous variable $\theta_i$ represents the cost of $x_i$. The ILP formulation of the optimal $k$-median is
\begin{align*}
\min\ & \textstyle\sum_{i} \theta_i\\
\text{s.t.}\ & \textstyle\sum_{j} y_j = k,\\
& \theta_i \geq D - \textstyle\sum_{j} (D - d_{ij})^+\, y_j
\end{align*}
for all $i$ and $D \in \{d_{ij}\}_j$. For integral $y$, the strongest of these constraints for $x_i$ is attained at the distance $D$ of $x_i$ to its nearest center, so that $\theta_i$ equals exactly this distance.

\spara{\OPTFID.} Let $h(i)$ denote the index of the historical center of $x_i$, i.e., $x_{h(i)} = \lh(x_i)$. A continuous variable $s_i \in [0,1]$ indicates whether $x_i$ keeps its label, meaning, $\lc(x_i) = \lh(x_i)$. A point can only keep its label if its historical center is still open, and $\clusterDist(\lh, \lc) \leq b$ requires that at least $n - b$ points keep their labels:
\begin{align*}
& s_i \leq y_{h(i)}, \qquad \textstyle\sum_{i} s_i \geq n - b,\\
& \theta_i \geq D - \textstyle\sum_{j} (D - d_{ij})^+\, y_j + (d_{i h(i)} - D)^+\, s_i
\end{align*}
for all $i$ and $D$. If $x_i$ keeps its label, the last term raises the bound to $d_{i h(i)}$, otherwise, $\theta_i$ is again the distance to the nearest center.

\spara{\OPTMC.} For each historical center $h_c \in \histC$ and each point $x_j$, a binary variable $z_{cj}$ indicates whether $\map(h_c) = x_j$. Let $c(i)$ denote the index of the historical cluster $H_{c(i)}$ that contains $x_i$. Each historical center is mapped to exactly one open center, and $s_i$ now indicates whether $\lc(x_i) = \map(\lh(x_i))$, so that $\clusterDist_\map(\lh, \lc) \leq b$ again requires at least $n - b$ such points:
\begin{align*}
& \textstyle\sum_{j} z_{cj} = 1, \qquad z_{cj} \leq y_j, \qquad \textstyle\sum_{i} s_i \geq n - b,\\
& \theta_i \geq D_1 - \textstyle\sum_{j} (D_1 - d_{ij})^+\, y_j + (D_2 - D_1)\, s_i\\
& \qquad - \textstyle\sum_{j} \big[(D_2 - d_{ij})^+ - (D_1 - d_{ij})^+\big]\, z_{c(i)j}
\end{align*}
for all $i$ and $D_1 \leq D_2$. These constraints are the dual constraints of the assignment of a single point. With $z$ fixed to the historical centers, they reduce to the constraints of \OPTFID. For integral $y$ and $z$, the strongest constraint again gives the exact cost of $x_i$.

In both ILP formulations, $s$ can be continuous, since for fixed integral $y$ and $z$, the remaining problem only selects at least $n - b$ points that keep their labels, and its linear relaxation has an integral optimum. Since the number of constraints on $\theta$ is quadratic or cubic in $n$, we add them on demand. First, we solve the linear relaxation with a cutting-plane loop. Then, the branch-and-cut of Gurobi adds violated constraints as lazy constraints at new incumbents and as user cuts at fractional nodes. We use the clusterings of the heuristics as start solutions, a time limit of 30 minutes per solve and a MIP gap of $0$. Between 4 and 7 solves per setting reached the time limit, 22 in total, all of them solves of \OPTMC. For 21 of them, the optimality gap was at most $1.3\%$, and for one it was $5.0\%$. For the unfinished solves, we use the best solution found. \OPTFID and the optimal $k$-median always terminated with a proven optimum, the optimal $k$-median after at most $16$ seconds.

\subsection{Parameters of the experiments}
\polyalgname and \fid were run on all datasets with $k \in \{5,10,15,20\}$ and $b \in \{0, 0.1n, 0.2n, \ldots, n\}\cup\{0.01n\}$ (235 configurations, 6815 time steps). The optimal algorithms were run for $k \in \{5,10\}$ on all datasets and for $k = 20$ on \wildfire and \onlineretail, each with $b \in \{0, 0.01n, 0.1n, 0.5n, n\}$ (56 configurations, 1624 time steps). For the running time, we additionally ran \polyalgname on \wildfire with a growing number of points. The experiments were run with separate and shared instances and with both variants of \baseline, giving four settings. All were run on a node of the Berzelius cluster, with 8 experiments in parallel. Time step~1 is excluded from all statistics, since it has no historical clustering.

\subsection{Results in all settings}
\Cref{tab:claims-settings} reports the main statistics of all four settings. All claims of \Cref{tab:results} hold in both settings with the optimal \baseline. With the \kmedianpp \baseline, they hold to a weaker extent, except that \fid improves on HIST more often than \polyalgname. The differences between the settings are explained by the choice of \baseline.

\spara{The budget with the \kmedianpp \baseline.} With the \kmedianpp \baseline, \polyalgname and \fid improve on HIST less often ($70.1\%$ and $80.5\%$ of the time steps for $b > 0$, separate instances). In $25\%$ of these time steps, HIST is already at least as cheap as the \baseline, so moving towards it cannot help. In the remaining time steps, \polyalgname and \fid improve on HIST in $98\%$ and $94\%$ of the cases for $b \geq 0.1n$.

\spara{The effect of $\map$ with the \kmedianpp \baseline.} With the \kmedianpp \baseline, \fid is cheaper than \polyalgname in $30\%$ of the time steps with $b < n$, mostly on \twitter, \uber and \wildfire. This disappears with the optimal \baseline, so it is not caused by $\map$. All centers of \polyalgname come from the \baseline, whereas \fid keeps the historical centers of the clusters it does not replace. With the weaker \kmedianpp \baseline, \fid can therefore combine good historical centers with single centers of the \baseline. In particular, in $22.6\%$ of the time steps with $b > 0$, HIST is at least as cheap as the \baseline, so \polyalgname keeps HIST, while \fid improves on HIST in $55\%$ of these time steps. The advantage of \polyalgname for small budgets remains. For $b = 0.1n$, it costs $1.20$ times the optimal $k$-median, compared to $1.53$ for \fid and $1.49$ for \OPTFID.

% Generated by plots/scripts/settings_table.py; requires booktabs.
\begin{table*}[t]
\centering
\small
\begin{tabular}{lrrrr}
\toprule
 & \multicolumn{2}{c}{Shared instances} & \multicolumn{2}{c}{Separate instances} \\
\cmidrule(lr){2-3} \cmidrule(lr){4-5}
\baseline & \kmedianpp & optimal & \kmedianpp & optimal \\
\midrule
\multicolumn{5}{l}{\emph{The budget pays off}} \\
\quad \polyalgname or \fid worse than HIST$^\ast$ & 0\% & 0\% & 0\% & \textbf{0\%} \\
\quad \polyalgname better than HIST, $b > 0$$^\ast$ & 73.1\% & 96.9\% & 70.1\% & \textbf{96.9\%} \\
\quad \fid better than HIST, $b > 0$$^\ast$ & 84.1\% & 92.2\% & 80.5\% & \textbf{91.1\%} \\
\quad HIST $\leq$ \baseline, $b > 0$$^\ast$ & 22.6\% & 0\% & 25.3\% & \textbf{0\%} \\
\midrule
\multicolumn{5}{l}{\emph{The effect of $\map$}} \\
\quad \polyalgname better than HIST, $b = 0$$^\ast$ & 37.1\% & \textbf{48.8\%} & 36.6\% & 48.3\% \\
\quad \polyalgname cheaper than \fid, $b < n$$^\ast$ & 52.0\% & \textbf{90.8\%} & 65.3\% & 94.9\% \\
\quad \polyalgname more expensive than \fid, $b < n$$^\ast$ & 30.0\% & \textbf{0.9\%} & 29.4\% & 2.3\% \\
\quad Smallest $b$ within 2\% of \baseline: {\polyalgname}$^\ast$ & $0.2n$ & $\mathbf{0.3n}$ & $0.2n$ & $0.3n$ \\
\quad \phantom{Smallest $b$ within 2\% of baseline:} {\fid}$^\ast$ & $0.8n$ & $\mathbf{n}$ & $0.8n$ & $n$ \\
\quad Cost at $b = 0.1n$: \polyalgname & 1.199 & \textbf{1.123} & 1.192 & 1.108 \\
\quad \phantom{Cost at $b = 0.1n$:} \fid & 1.534 & \textbf{1.489} & 1.481 & 1.456 \\
\quad \phantom{Cost at $b = 0.1n$:} \OPTFID & 1.494 & \textbf{1.457} & 1.441 & 1.425 \\
\midrule
\multicolumn{5}{l}{\emph{Distance to the optimum}} \\
\quad {\baseline} / optimal $k$-median, median & \textbf{1.075} & 1.000 & 1.073 & 1.000 \\
\quad {\polyalgname} / \OPTMC: median & \textbf{1.069} & 1.000 & 1.065 & 1.000 \\
\quad \phantom{{\polyalgname} / \OPTMC:} at most 1.10 & \textbf{63.4\%} & 88.8\% & 67.5\% & 89.6\% \\
\quad \phantom{{\polyalgname} / \OPTMC:} at most 1.20 & \textbf{92.0\%} & 98.0\% & 92.0\% & 98.0\% \\
\quad \phantom{{\polyalgname} / \OPTMC:} maximum & \textbf{1.602} & 1.369 & 1.604 & 1.335 \\
\quad \phantom{{\polyalgname} / \OPTMC:} maximum, $b \geq 0.5n$ & \textbf{1.602} & 1.020 & 1.604 & 1.019 \\
\midrule
\multicolumn{5}{l}{\emph{Running time}} \\
\quad \polyalgname per time step: median (ms)$^\ast$ & \textbf{1.2} & 1.2 & 1.2 & 1.2 \\
\quad \phantom{\polyalgname per time step:} maximum (ms)$^\ast$ & \textbf{23} & 22 & 18 & 18 \\
\quad \baseline per time step, median (ms)$^\dagger$ & \textbf{5.9} & 1220 & 5.9 & 1114 \\
\quad {\OPTMC} / \polyalgname per time step, median & $\mathbf{6.9 \cdot 10^3}$ & $6.5 \cdot 10^3$ & $7.1 \cdot 10^3$ & $6.6 \cdot 10^3$ \\
\quad $R^2$ of the runtime fit: \wildfire, $k = 5$ & \textbf{0.997} & 0.996 & 0.991 & 0.983 \\
\quad \phantom{$R^2$ of the runtime fit:} \wildfire, $k = 10$ & \textbf{0.997} & 0.997 & 0.999 & 0.996 \\
\quad \phantom{$R^2$ of the runtime fit:} per time step$^\dagger$ & \textbf{0.675} & 0.567 & 0.805 & 0.813 \\
\midrule
Exact solves at the time limit & 5 & 7 & 4 & 6 \\
\bottomrule
\end{tabular}
\caption{Main statistics of the four settings. Bold: the setting the text uses for the claim. Rows marked $^\ast$ use all 6815 time steps of the heuristic runs, rows marked $^\dagger$ the 6525 time steps of the heuristic runs without exact solvers, and the other rows the 1624 time steps with exact solutions (time step~1 excluded). Costs are relative to the optimal $k$-median of the instance and averaged over the time steps. ``Within 2\% of \baseline'': mean cost at most 1.02 times the cost of the \baseline the algorithm receives. \baseline per time step: running time of the clustering \polyalgname and \fid receive. $R^2$: fit of $a \cdot n b + c \cdot k n \log n + d$ (see \Cref{apx:runtime}), for \wildfire to the total runtime of the \wildfire runs with a growing number of points, which ran one at a time, and per time step to the per-time-step runtimes of the main runs, which ran in parallel.}
\label{tab:claims-settings}
\end{table*}

\subsection{Running time}
\label{apx:runtime}
To relate the running time of \polyalgname to the bound $\bigO(nb + kn\log n)$, we additionally ran \polyalgname on \wildfire with a growing number of points, one run at a time (shared instances, \kmedianpp \baseline). We fit the model $T = a \cdot n b + c \cdot k n \log n + d$ to the total running time $T$ of each run by least squares, where $n$ is the number of points of a time step, $a$, $c$ and $d$ are fitted coefficients, and both terms are summed over the time steps. The fit yields $R^2 = 0.997$ for both $k = 5$ and $k = 10$, and the running time grows almost linearly in $n$ (log-log slope between $1.02$ and $1.07$). Since $b$ is proportional to $n$ in these runs, the bound grows quadratically in $n$. The almost linear growth shows that the term $kn\log n$ dominates for these instance sizes.

\spara{Running time per time step.} Fitted to the 6525 per-time-step running times of \polyalgname in the runs without exact solvers, the model $T = a \cdot n b + c \cdot k n \log n + d$ reaches only $R^2 = 0.68$, since the experiments ran in parallel and single measurements of about a millisecond are noisy. It still fits better than the models with only one of its two terms, $a \cdot n b + d$ ($R^2 = 0.61$) and $c \cdot k n \log n + d$ ($R^2 = 0.38$), and better than the models $a \cdot n + d$ ($R^2 = 0.48$) and $a \cdot n^2 + d$ ($R^2 = 0.49$).

\subsection{Results per dataset}
\Cref{tab:approx-factor-form,tab:runtime-factor-form,tab:runtime-factor-fid} break the distance to the optimum and the running time down by dataset, in the setting of the corresponding claims. On every dataset, \polyalgname stays within a factor of $1.61$ of \OPTMC, and \OPTMC is slower than \polyalgname by at least a factor of $130$ in every time step.

% Requires \usepackage{booktabs}.
\begin{table*}[t]
\centering
\footnotesize
\setlength{\tabcolsep}{2pt}
\providecommand{\kgap}{1em}% Extra space between the columns of different k.
\begin{tabular}{lrrrrr@{\hspace{\tabcolsep}}p{\kgap}@{\hspace{\tabcolsep}}rrrrr}
\toprule
 & \multicolumn{5}{c}{$k=5$} & & \multicolumn{5}{c}{$k=10$} \\
\cmidrule(lr){2-6} \cmidrule(lr){8-12}
Dataset & $b=0$ & $b=0.01n$ & $b=0.1n$ & $b=0.5n$ & $b=n$ & & $b=0$ & $b=0.01n$ & $b=0.1n$ & $b=0.5n$ & $b=n$ \\
\midrule
\wildfire & 1.0614 & 1.0663 & 1.0576 & 1.0409 & 1.0409 & & 1.0777 & 1.1035 & 1.1298 & 1.1057 & 1.1057 \\
\uber & 1.0376 & 1.0361 & 1.0402 & 1.0474 & 1.0474 & & 1.0668 & 1.0895 & 1.1076 & 1.1001 & 1.1001 \\
\twitter & 1.0070 & 1.0094 & 1.0069 & 1.0060 & 1.0060 & & 1.0115 & 1.0155 & 1.0375 & 1.0457 & 1.0457 \\
\onlineretail$^{\dagger}$ & 1.1306 & 1.1206 & 1.0420 & 1.0263 & 1.0263 & & 1.1950 & 1.1939 & 1.1713 & 1.1231 & 1.1231 \\
\power & 1.1181 & 1.1238 & 1.1208 & 1.0643 & 1.0643 & & 1.1149 & 1.1380 & 1.1528 & 1.1006 & 1.1013 \\
\midrule
Mean & 1.0710 & 1.0713 & 1.0535 & 1.0370 & 1.0370 & & 1.0932 & 1.1081 & 1.1198 & 1.0950 & 1.0952 \\
Max & 1.3925 & 1.3758 & 1.5741 & 1.6017 & 1.6017 & & 1.5178 & 1.4934 & 1.5456 & 1.4754 & 1.4754 \\
\bottomrule
\end{tabular}
\caption{Shared instances, \kmedianpp \baseline. Approximation factor of \polyalgname: cost of \polyalgname divided by the cost of \OPTMC, averaged over all time steps. For each $k$ and $b$, Mean averages over the time steps of all datasets, Max is the largest ratio of a single time step. $^{\dagger}$Includes \OPTMC solves stopped by the time limit (5 in total), where the ratio is relative to the best solution found rather than the optimum.}
\label{tab:approx-factor-form}
\end{table*}

% Requires \usepackage{booktabs}.
\begin{table*}[t]
\centering
\footnotesize
\setlength{\tabcolsep}{2pt}
\providecommand{\kgap}{1em}% Extra space between the columns of different k.
\begin{tabular}{lrrrrr@{\hspace{\tabcolsep}}p{\kgap}@{\hspace{\tabcolsep}}rrrrr}
\toprule
 & \multicolumn{5}{c}{$k=5$} & & \multicolumn{5}{c}{$k=10$} \\
\cmidrule(lr){2-6} \cmidrule(lr){8-12}
Dataset & $b=0$ & $b=0.01n$ & $b=0.1n$ & $b=0.5n$ & $b=n$ & & $b=0$ & $b=0.01n$ & $b=0.1n$ & $b=0.5n$ & $b=n$ \\
\midrule
\wildfire & $1.4{\cdot}10^{3}$ & $1.3{\cdot}10^{4}$ & $1.5{\cdot}10^{4}$ & $6.8{\cdot}10^{3}$ & $4.1{\cdot}10^{3}$ & & $9.1{\cdot}10^{2}$ & $5.8{\cdot}10^{3}$ & $6.2{\cdot}10^{3}$ & $5.8{\cdot}10^{3}$ & $2.3{\cdot}10^{3}$ \\
\uber & $2.4{\cdot}10^{3}$ & $4.4{\cdot}10^{4}$ & $3.6{\cdot}10^{4}$ & $2.5{\cdot}10^{4}$ & $7.6{\cdot}10^{3}$ & & $1.2{\cdot}10^{3}$ & $7.7{\cdot}10^{3}$ & $2.6{\cdot}10^{4}$ & $2.4{\cdot}10^{4}$ & $8.2{\cdot}10^{3}$ \\
\twitter & $2.3{\cdot}10^{3}$ & $2.7{\cdot}10^{5}$ & $9.2{\cdot}10^{4}$ & $2.9{\cdot}10^{4}$ & $1.1{\cdot}10^{4}$ & & $1.5{\cdot}10^{3}$ & $4.4{\cdot}10^{4}$ & $1.0{\cdot}10^{5}$ & $3.7{\cdot}10^{4}$ & $1.3{\cdot}10^{4}$ \\
\onlineretail$^{\dagger}$ & $1.9{\cdot}10^{3}$ & $1.2{\cdot}10^{5}$ & $1.3{\cdot}10^{5}$ & $2.9{\cdot}10^{4}$ & $9.6{\cdot}10^{3}$ & & $1.0{\cdot}10^{3}$ & $1.5{\cdot}10^{5}$ & $1.0{\cdot}10^{5}$ & $2.4{\cdot}10^{4}$ & $7.7{\cdot}10^{3}$ \\
\power & $1.8{\cdot}10^{3}$ & $4.0{\cdot}10^{4}$ & $4.4{\cdot}10^{4}$ & $4.4{\cdot}10^{4}$ & $1.1{\cdot}10^{4}$ & & $1.2{\cdot}10^{3}$ & $1.3{\cdot}10^{4}$ & $2.3{\cdot}10^{4}$ & $3.1{\cdot}10^{4}$ & $9.1{\cdot}10^{3}$ \\
\midrule
Mean & $1.9{\cdot}10^{3}$ & $9.6{\cdot}10^{4}$ & $6.3{\cdot}10^{4}$ & $2.7{\cdot}10^{4}$ & $8.7{\cdot}10^{3}$ & & $1.2{\cdot}10^{3}$ & $4.5{\cdot}10^{4}$ & $5.2{\cdot}10^{4}$ & $2.4{\cdot}10^{4}$ & $8.0{\cdot}10^{3}$ \\
Min & $1.7{\cdot}10^{2}$ & $1.1{\cdot}10^{3}$ & $1.8{\cdot}10^{3}$ & $2.0{\cdot}10^{3}$ & $1.1{\cdot}10^{3}$ & & $1.5{\cdot}10^{2}$ & $8.7{\cdot}10^{2}$ & $1.8{\cdot}10^{3}$ & $1.3{\cdot}10^{3}$ & $1.3{\cdot}10^{2}$ \\
\bottomrule
\end{tabular}
\caption{Shared instances, \kmedianpp \baseline. Runtime factor of \OPTMC over \polyalgname: total runtime of \OPTMC divided by the total runtime of \polyalgname over all time steps. For each $k$ and $b$, Mean averages the factors of all datasets, Min is the smallest factor of a single time step. $^{\dagger}$Includes \OPTMC solves stopped by the time limit (5 in total), so the factor is a lower bound.}
\label{tab:runtime-factor-form}
\end{table*}

% Requires \usepackage{booktabs}.
\begin{table*}[t]
\centering
\footnotesize
\setlength{\tabcolsep}{2pt}
\providecommand{\kgap}{1em}% Extra space between the columns of different k.
\begin{tabular}{lrrrrr@{\hspace{\tabcolsep}}p{\kgap}@{\hspace{\tabcolsep}}rrrrr}
\toprule
 & \multicolumn{5}{c}{$k=5$} & & \multicolumn{5}{c}{$k=10$} \\
\cmidrule(lr){2-6} \cmidrule(lr){8-12}
Dataset & $b=0$ & $b=0.01n$ & $b=0.1n$ & $b=0.5n$ & $b=n$ & & $b=0$ & $b=0.01n$ & $b=0.1n$ & $b=0.5n$ & $b=n$ \\
\midrule
\wildfire & $1.8{\cdot}10^{3}$ & $1.5{\cdot}10^{4}$ & $6.1{\cdot}10^{3}$ & $3.1{\cdot}10^{3}$ & $8.4{\cdot}10^{2}$ & & $1.2{\cdot}10^{3}$ & $4.9{\cdot}10^{3}$ & $4.1{\cdot}10^{2}$ & $3.1{\cdot}10^{2}$ & $6.7{\cdot}10^{1}$ \\
\uber & $2.3{\cdot}10^{3}$ & $2.4{\cdot}10^{4}$ & $6.9{\cdot}10^{3}$ & $1.3{\cdot}10^{4}$ & $2.4{\cdot}10^{3}$ & & $1.8{\cdot}10^{3}$ & $3.4{\cdot}10^{3}$ & $5.0{\cdot}10^{2}$ & $6.0{\cdot}10^{2}$ & $1.8{\cdot}10^{2}$ \\
\twitter & $3.4{\cdot}10^{3}$ & $7.0{\cdot}10^{4}$ & $8.4{\cdot}10^{4}$ & $1.2{\cdot}10^{4}$ & $3.4{\cdot}10^{3}$ & & $2.2{\cdot}10^{3}$ & $4.1{\cdot}10^{4}$ & $2.6{\cdot}10^{3}$ & $1.1{\cdot}10^{3}$ & $3.0{\cdot}10^{2}$ \\
\onlineretail & $1.8{\cdot}10^{3}$ & $4.0{\cdot}10^{4}$ & $3.3{\cdot}10^{4}$ & $1.1{\cdot}10^{4}$ & $1.6{\cdot}10^{3}$ & & $1.4{\cdot}10^{3}$ & $4.2{\cdot}10^{4}$ & $1.2{\cdot}10^{3}$ & $5.8{\cdot}10^{2}$ & $8.3{\cdot}10^{1}$ \\
\power & $1.6{\cdot}10^{3}$ & $6.1{\cdot}10^{4}$ & $8.9{\cdot}10^{4}$ & $1.1{\cdot}10^{4}$ & $1.4{\cdot}10^{3}$ & & $1.2{\cdot}10^{3}$ & $2.1{\cdot}10^{3}$ & $2.9{\cdot}10^{3}$ & $4.9{\cdot}10^{2}$ & $9.4{\cdot}10^{1}$ \\
\midrule
Mean & $2.2{\cdot}10^{3}$ & $4.2{\cdot}10^{4}$ & $4.4{\cdot}10^{4}$ & $1.0{\cdot}10^{4}$ & $1.9{\cdot}10^{3}$ & & $1.6{\cdot}10^{3}$ & $1.9{\cdot}10^{4}$ & $1.5{\cdot}10^{3}$ & $6.2{\cdot}10^{2}$ & $1.4{\cdot}10^{2}$ \\
Min & $5.9{\cdot}10^{2}$ & $2.8{\cdot}10^{2}$ & $5.5{\cdot}10^{2}$ & $9.5{\cdot}10^{2}$ & $2.7{\cdot}10^{2}$ & & $4.3{\cdot}10^{2}$ & $9.0{\cdot}10^{0}$ & $3.7{\cdot}10^{1}$ & $6.6{\cdot}10^{1}$ & $1.9{\cdot}10^{1}$ \\
\bottomrule
\end{tabular}
\caption{Shared instances, \kmedianpp \baseline. Runtime factor of \OPTFID over \fid: total runtime of \OPTFID divided by the total runtime of \fid over all time steps. For each $k$ and $b$, Mean averages the factors of all datasets, Min is the smallest factor of a single time step.}
\label{tab:runtime-factor-fid}
\end{table*}

\subsection{Additional plots}
The remaining figures show the cost over time for all runs on the five datasets with $k\in \{5,10,20\}$ and $b\in \{0.01n,0.1n,0.5n\}$, in all four settings, as well as the running time of \polyalgname on every dataset and on \wildfire with a growing number of points.

\FloatBarrier

\newcommand{\resultfigure}[6]{%
    \begin{figure*}
        \centering
        \includegraphics[width=\textwidth]{
            arxiv/plots/#5/stacked_#1_k#3_t30_b0.01_0.1_0.5.png
        }
        \caption{Cost over time relative to the optimal $k$-median on the #2 dataset with $k = #3$ (#6)
        for $b \in \{0.01n, 0.1n, 0.5n\}$.}
        \label{fig:#5-#4-all-k#3}
    \end{figure*}
}

\foreach \setting/\settingname in {
    shared_optimal/{shared instances, optimal \baseline},
    shared_kmedianppwpost/{shared instances, \kmedianpp \baseline},
    separate_optimal/{separate instances, optimal \baseline},
    separate_kmedianppwpost/{separate instances, \kmedianpp \baseline}%
}{
    \foreach \file/\name/\id in {
        wildfire/{\wildfire}/wildfire,
        online_retail/{\onlineretail}/onlineretail,
        household_power/{\power}/power,
        twitter/{\twitter}/twitter,
        uber/{\uber}/uber%
    }{
        \foreach \k in {5,10,20}{
            \resultfigure{\file}{\name}{\k}{\id}{\setting}{\settingname}
        }
    }
    \clearpage
}

\foreach \file/\name/\id in {
    wildfire/{\wildfire}/wildfire,
    online_retail/{\onlineretail}/onlineretail,
    household_power/{\power}/power,
    twitter/{\twitter}/twitter,
    uber/{\uber}/uber%
}{
    \begin{figure*}
        \centering
        \includegraphics[width=\textwidth]{
            arxiv/plots/shared_kmedianppwpost/runtime_form_\file.png
        }
        \caption{Running time of \polyalgname on the \name dataset (shared instances, \kmedianpp \baseline) for four $k$ values: $5, 10, 15$ and $20$ and for $b$ values from $0$ to $n$ in steps of $0.1n$.}
        \label{fig:\id-runtime}
    \end{figure*}
}

\begin{figure*}
        \centering
        \includegraphics[width=\textwidth]{
            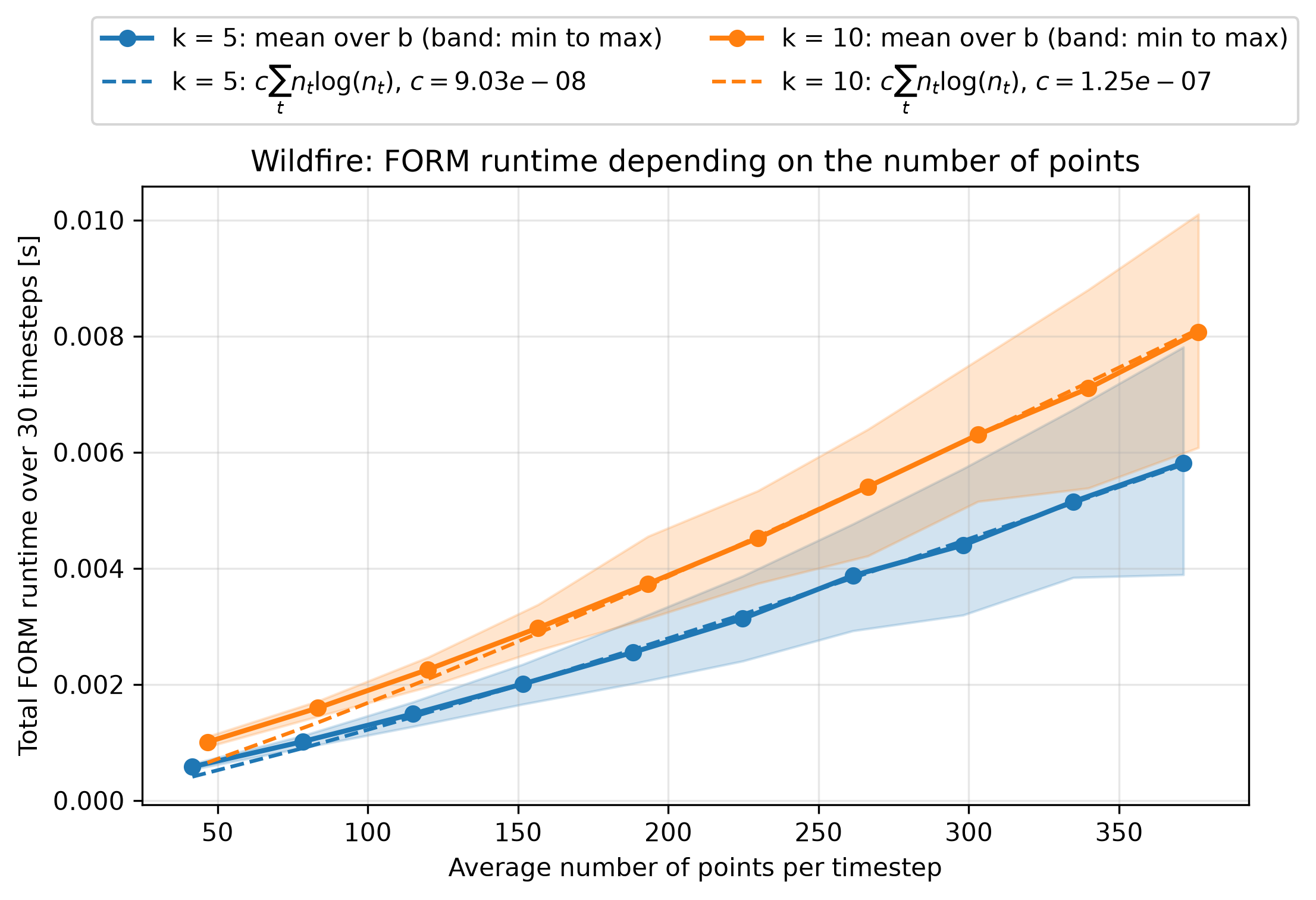
        }
        \caption{Total running time of \polyalgname over $T = 30$ time steps on subsamples of the \wildfire dataset (shared instances, \kmedianpp \baseline), for $k \in \{5, 10\}$, averaged over $b \in \{0, 0.1n, \dots, n\}$ (bands: fastest to slowest $b$).
Dashed lines show the fit $c \sum_t n_t \log n_t$.}
        \label{fig:wildfire-n-runtime}
    \end{figure*}

\end{document}